\documentclass[11pt]{article}
\usepackage[margin=1in]{geometry}
\usepackage{amsmath,amssymb,amsthm}
\usepackage[T1]{fontenc}
\usepackage{lmodern}
\usepackage{microtype}
\usepackage{booktabs}
\usepackage{needspace}
\usepackage[square,authoryear]{natbib}
\usepackage{tikz}
\usepackage{xcolor}
\usepackage[breaklinks]{hyperref}
\hypersetup{
  hypertexnames=false,
  colorlinks=true,
  pdftitle={The True Complexity of Gradient Descent},
  pdfauthor={},
  linkcolor={rgb:red,0.12;green,0.10;red,0.48},
  citecolor={rgb:red,0.18;green,0.42;blue,0.18},
  urlcolor={rgb:red,0.05;green,0.25;blue,0.65}
}
\newcommand{\doi}[1]{\href{https://doi.org/#1}{doi:\nolinkurl{#1}}}

\newtheorem{theorem}{Theorem}
\newtheorem{lemma}{Lemma}
\newtheorem{corollary}{Corollary}
\theoremstyle{remark}
\newtheorem{remark}[theorem]{Remark}

\newcommand{\R}{\mathbb R}
\newcommand{\norm}[1]{\lVert #1\rVert_\infty}
\newcommand{\clip}{\operatorname{clip}}
\newcommand{\Lip}{\operatorname{Lip}}
\newcommand{\EOL}{{\normalfont\scshape End-of-Line}}

\newcommand{\vect}[1]{\mathbf{#1}}
\newcommand{\mat}[1]{\mathbf{#1}}
\newcommand{\grad}{\nabla}
\newcommand{\vzero}{\vect{0}}
\newcommand{\one}{\vect{1}}
\newcommand{\vDelta}{\boldsymbol{\Delta}}

\def\vzero{{\bm{0}}}

\usepackage{bm}

\def\vb{{\bm{b}}}

\def\vd{{\bm{d}}}
\def\ve{{\bm{e}}}

\def\vg{{\bm{g}}}

\def\vp{{\bm{p}}}
\def\vq{{\bm{q}}}

\def\vu{{\bm{u}}}
\def\vv{{\bm{v}}}
\def\vw{{\bm{w}}}
\def\vx{{\bm{x}}}

\def\vz{{\bm{z}}}

\newcommand{\vG}{{G}}
\newcommand{\vT}{{T}}
\newcommand{\vU}{{U}}
\newcommand{\vV}{{V}}

\newcommand{\PLS}{\ensuremath{\mathsf{PLS}}}
\newcommand{\CLS}{\ensuremath{\mathsf{CLS}}}
\newcommand{\PPAD}{\ensuremath{\mathsf{PPAD}}}
\newcommand{\EOPL}{\ensuremath{\mathsf{EOPL}}}
\newcommand{\NP}{\ensuremath{\mathsf{NP}}}
\newcommand{\coNP}{\ensuremath{\mathsf{coNP}}}
\newcommand{\sharpP}{\ensuremath{\mathsf{\#P}}}
\newcommand{\eps}{\varepsilon}

\newcommand{\EOLNC}{{\normalfont\scshape End-of-Line-NoCycles}}

\newcommand{\gap}{\operatorname{gap}}
\newcommand{\dist}{\operatorname{dist}}
\newcommand{\diag}{\operatorname{diag}}
\newcommand{\sign}{\operatorname{sign}}
\newtheorem{proposition}{Proposition}

\NewCommandCopy{\originalcitep}{\citep}
\NewCommandCopy{\originalcitet}{\citet}
\NewCommandCopy{\originalcitealp}{\citealp}
\RenewDocumentCommand{\citep}{s}{\originalcitep*}
\RenewDocumentCommand{\citet}{s}{\originalcitet*}
\RenewDocumentCommand{\citealp}{s}{\originalcitealp*}

\definecolor{pathblue}{RGB}{24,79,141}
\definecolor{pathred}{RGB}{158,55,37}
\usepackage{authblk}

\definecolor{pathblue}{RGB}{24,79,141}
\definecolor{pathred}{RGB}{158,55,37}
\usepackage[most]{tcolorbox}

\definecolor{CardinalRed}{HTML}{C41E3A}
\definecolor{Dartmouth}{HTML}{00693E}
\definecolor{TheoremBlueFrame}{RGB}{25,92,170}
\definecolor{TheoremBlueBack}{RGB}{245,249,255}

\newenvironment{theorembox}{\begin{tcolorbox}[enhanced,breakable,
 colframe=TheoremBlueBack,colback=TheoremBlueBack,
 top=2pt,bottom=2pt,left=4pt,right=4pt]}{\end{tcolorbox}}
\newenvironment{lemmabox}{\begin{tcolorbox}[enhanced,breakable,
 colframe=green!5,colback=green!5,top=2pt,bottom=2pt,left=4pt,right=4pt]}{\end{tcolorbox}}

\makeatletter
\newcommand{\breakafterauthor}[1]{%
    \AtBeginDocument{%
        \@namedef{@sep\the\numexpr#1+1\relax}{,\\[0.3em]}%
    }%
}
\makeatother

\title{The True Complexity of Gradient Descent}

\author[1,2]{Andreas Kontogiannis}
\author[3]{Ioannis Panageas}
\author[2,4]{Christos H. Papadimitriou}
\breakafterauthor{3}
\author[2,5]{Vasilis Pollatos}
\author[3]{Jingming Yan}

\affil[1]{National Technical University of Athens}
\affil[2]{Archimedes, Athena Research Center, Greece}
\affil[3]{University of California, Irvine}
\affil[4]{Columbia University}
\affil[5]{National and Kapodistrian University of Athens}

\date{}

\begin{document}
\maketitle
\vspace{-3.7em}
\begin{abstract}
A gradient descent step requires only the gradient. Does access to the
objective help in finding a fixed point? We prove that, given a linear
arithmetic circuit for $\grad f$ without a circuit for $f$, computing
an approximate fixed point of projected gradient descent is $\PPAD$-complete
on the unit square. Our reduction gives a conservative embedding of
\EOL{}. After rescaling, the update is pure gradient descent and every
orbit converges, yet finding a fixed point remains $\PPAD$-complete.
In sharp contrast, with circuits for both $f$ and $\grad f$,
approximate KKT is known to be $\CLS$-complete.

We also prove a discrete counterpart. \EOL{} remains $\PPAD$-complete
even if its graph is acyclic and admits a polynomial-size potential
circuit whose description is withheld. In both settings the distinction
between $\CLS$ and $\PPAD$ concerns the ability to compute a potential.
\end{abstract}

\clearpage

\tableofcontents

\clearpage

\section{Introduction}

What is the complexity of gradient descent? A striking feature of gradient descent is that the objective itself plays no role in the update. Suppose that we are given just
enough information to run it. A circuit for the gradient of a $C^1$
function $f$ on $[0,1]^2$ lets us take a projected gradient step
$$
                        \vu\longmapsto\Pi(\vu-\grad f(\vu)),
$$
where $\Pi$ denotes the projection onto the square. How hard is it to \emph{find} a fixed point? We may
inspect the circuit and use any algorithm, even one that never takes a gradient step. Given that the gradient uniquely determines the objective up to an additive constant, should access to the objective make this computational problem any easier?

A fixed point exists for two reasons. The update is a continuous map
of the square into itself, so Brouwer's theorem applies. Alternatively, \(f\) attains a minimum on the square, and every minimizer satisfies the Karush–Kuhn–Tucker (KKT) conditions, which coincide with the fixed point conditions of projected gradient descent. The first
argument suggests $\PPAD$ \citep{pap}. The second suggests $\PLS$
\citep{jpy}.  \citet{dp} introduced continuous local search ($\CLS$) to capture this
duality.  Importantly, \citet{fghs} proved that $\CLS=\PPAD\cap\PLS$ and that finding
an approximate KKT point given circuits for $f$ and $\grad f$ is
$\CLS$-complete.


 What happens if we remove the circuit for \(f\) from the input? Both existence
arguments remain intact. We can still evaluate the Brouwer map
and choose a downhill neighbor on a sufficiently fine grid whenever
the stationarity test fails. However, the local search argument
requires an efficient way to evaluate a potential that decreases
with each move.

Our question is also motivated by the recent work of \cite{wang}, who constructs efficiently computable dynamics that converge to a Nash equilibrium from every initial condition. Wang’s result suggests that global convergence alone may impose surprisingly little restriction on the computational complexity of finding a fixed point. Gradient descent, however, possesses considerably more structure. Its displacement field is \textit{conservative}, and the objective itself serves as a Lyapunov function for sufficiently small step sizes. Could these additional properties account for the difference between CLS and PPAD?

Interestingly, a key ingredient of Wang’s construction is a reduction from \EOL{} to acyclic instances. Every such instance admits a potential that strictly increases along each directed edge. However, the existence of such a potential does not immediately provide an efficient way to evaluate it. These observations lead us to the following question.

\begin{center}
\emph{Does the existence of a potential suffice to put a $\PPAD$ problem in $\CLS$?}
\end{center}
An affirmative answer would imply $\PPAD = \CLS$. We show that given only a circuit for the gradient, finding an approximate fixed point of gradient descent is $\PPAD$-complete, even when every trajectory converges to a fixed point and the objective strictly decreases at every nonfixed point. 
We also establish a discrete counterpart of this result. \EOL{} remains $\PPAD$-complete even when its graph is acyclic and admits a polynomial-size circuit computing a strictly increasing potential, provided that the circuit itself is withheld.

Taken together, our results suggest that the distinction between $\CLS$ and $\PPAD$ is fundamentally computational rather than topological. Indeed, \(\PPAD\)-completeness persists even in the presence of a potential and under guarantees of global convergence. What appears to matter is whether one can efficiently evaluate a potential that certifies progress.

\subsection{Our results}

\paragraph{Finding a fixed point from the gradient.}
A \emph{linear arithmetic circuit} has rational constants and gates for $\{+, -, \times_\zeta, \min, \max\}$, where $\times_\zeta$ denotes multiplication by a constant. Its size includes the bit lengths of the constants. Set
\[
    \vT_{\vG}(\vu)=\Pi(\vu-\vG(\vu)) \quad \text{and} \quad \gap_{\vG}(\vu)=\norm{\vu-\vT_{\vG}(\vu)} .
\]
The input is a linear arithmetic circuit $\vG\colon[0,1]^2\to\R^2$,
promised to be the gradient of a $C^1$ function, and a nonnegative rational
accuracy $\eps$ in binary. We seek a rational $\vu$ of polynomial encoding
length with $\gap_{\vG}(\vu)\le\eps$. We say that $\vG$ points \emph{strictly
outward} if $G_i(\vu)<0$ on $u_i=0$ and $G_i(\vu)>0$ on $u_i=1$.
At a corner both requirements apply.

\begin{theorembox}
\begin{theorem}\label{thm:main}
For every fixed rational $0\leq\eps<1/2$, given only a linear arithmetic
circuit for $\vG=\grad f$ on $[0,1]^2$, finding a rational point $\vu$
of polynomial encoding length satisfying
\begin{equation}\label{eq:goal}
       \gap_{\vG}(\vu)=\norm{\vu-\Pi(\vu-\vG(\vu))}\leq\eps
\end{equation}
is $\PPAD$-complete. Hardness holds even when $f$ is continuously
differentiable and piecewise quadratic and $\vG$ points strictly
outward. For $\eps\geq1/2$, the center $(1/2,1/2)$ satisfies
\eqref{eq:goal} for every input circuit.
\end{theorem}
\end{theorembox}


The Lipschitz constant of $\vG$ can be exponential. With a polynomial
Lipschitz bound and constant accuracy, a search over a polynomial-size grid would
suffice in two dimensions. We can instead normalize the Lipschitz constant
and ask for inverse-exponential accuracy. This rescaling also lets us
dispense with projection altogether.

\begin{theorembox}
\begin{theorem}\label{thm:pure}
Given only a linear arithmetic circuit for $\grad f$ on the square,
finding a fixed point of $\vT(\vu)=\vu-\grad f(\vu)$ is $\PPAD$-complete even
under the following restrictions. The map takes
$[0,1]^2$ into its interior, $f$ is continuously differentiable and piecewise
quadratic, and $|f|,\|\grad f\|_2,\Lip_2(\grad f)\le 1$. From every initial
condition the iterates converge to a fixed point. The same completeness result holds for finding a rational $\vu$ of
polynomial encoding length with $\norm{\vu-\vT(\vu)}\le 2^{-b}$,
given $2^{-b}$ in binary, where $b$ is a positive integer.
\end{theorem}
\end{theorembox}

Here $\Lip_2$ uses Euclidean norms. Thus every problem in $\PPAD$ can be
encoded in a conservative system on the square. The integral of the
displacement around any closed piecewise smooth curve is zero, and the
objective decreases strictly at every nonfixed point. The convergence proof gives no polynomial bound on the number of steps.

\paragraph{Can cycles account for the difference?}
In \EOL{}, predecessor and successor circuits describe a graph of
indegree and outdegree at most one. Given a source, we seek another
source or a sink. If we also receive an integer potential circuit and
may report an edge on which it fails to increase, we obtain
End-of-Potential-Line \citep{fgms}, whose associated class is
$\EOPL=\CLS$ \citep{goos,fghs}. If the potential increases on all edges,
the graph consists of paths and isolated vertices. How hard is it to
find an endpoint if we are told just this much?

We call the resulting problem \EOLNC{}.
\citet[Lemma~5.5]{wang} gives a reduction from \EOL{} to \EOLNC{}.
We show that the problem remains $\PPAD$-complete even when a polynomial-size potential circuit exists (Theorem~\ref{thm:acyclic}). We also give a
second reduction that removes all cycles
while preserving each source and sink exactly once
(Theorem~\ref{thm:acyclic-bijection}). For instance, one path together
with any number of cycles becomes one path and isolated vertices.
The hardness result allows multiple paths.

\begin{table}[htbp]
\centering
\small
\begin{tabular*}{\textwidth}{@{\extracolsep{\fill}}lcl@{}}
\toprule
Search problem & Potential circuit supplied & Potential only promised\\
\midrule
Find another endpoint & $\CLS$-complete
    & $\PPAD$-complete (Thm.~\ref{thm:acyclic})\\
Find an approximate KKT point & $\CLS$-complete
    & $\PPAD$-complete (Cor.~\ref{cor:standard})\\
\bottomrule
\end{tabular*}
\caption{What changes when the potential is withheld? In the first row
the supplied circuit may also be challenged by exhibiting a nonincreasing
edge. In the second row the gradient representation,
Lipschitz bound and KKT test are identical. In both rows hardness
holds on inputs satisfying the promises.}
\label{tab:distinction}
\end{table}

\paragraph{Comparing the input models.}
The KKT result of \citet{fghs} allows well-behaved arithmetic circuits
for both $f$ and $\grad f$, together with a Lipschitz bound. These
circuits allow comparisons and a logarithmic number of products of two nonconstant inputs along each path.
The linear restriction in Theorem~\ref{thm:main} applies to the gradient.
Requiring a \emph{linear} circuit also for a $C^1$ objective would make
the objective affine, since its continuous gradient could take only
finitely many values. Corollary~\ref{cor:standard} gives the comparison
in Table~\ref{tab:distinction} using the original KKT accuracy criterion.
In the gradient-only problem we promise the existence of a compatible
objective. We make no assumption on the size of a circuit for it.

\paragraph{Why not integrate the gradient?}
The gradient determines every difference $f(\vu)-f(\vv)$. If we could
compute these differences efficiently to any requested polynomial
number of bits, even just on the instances of Theorem~\ref{thm:main},
we would obtain $\PPAD=\CLS$ (Proposition~\ref{cor:values}). On the same family of instances, approximating one difference at two specified points to
a specified inverse-exponential precision (Theorem~\ref{thm:hardvalues}) is $\sharpP$-hard.
For general linear gradient circuits the same hardness holds within
additive error $1/4$ already on the unit interval (Theorem~\ref{thm:count}).
Yet there we can find a stationary point by bisection. This is why
hardness of integration alone cannot settle our search problem.

\paragraph{What if the circuit fails the promise?}
Recognizing whether a circuit computes a gradient is $\coNP$-complete
already on the square. A failure, however, has a short certificate.
Allowing the algorithm to return such a certificate in place of a fixed
point gives a total $\PPAD$-complete problem
(Theorem~\ref{thm:rec} and Corollary~\ref{cor:total}).

\paragraph{One minimizing and one maximizing variable.}
The embedding also gives $\PPAD$-completeness for first-order
stationarity of $\min_{x\in[0,1]}\max_{y\in[0,1]} f(x,y)$ given only
the two partial derivatives (Corollary~\ref{cor:mm}). Negating one
component of a gradient can destroy conservativeness. We choose the
signs \emph{before} constructing the scalar function. Both derivatives
then come from the same payoff. Whether the same hardness holds in
two dimensions when a payoff circuit is also supplied remains open.

\subsection{Technical overview}

We describe the main ideas behind the proof of
Theorem~\ref{thm:main}. Membership in $\PPAD$ follows from the
characterization $\mathsf{LinearFIXP}=\PPAD$ of \citet{ey}, as
the projected gradient descent update can be implemented by a
linear arithmetic circuit. The main challenge is establishing
$\PPAD$-hardness.

Starting from an arbitrary \EOL{} instance, our goal is to
construct a polynomial-size linear arithmetic circuit computing
the gradient $\vG=\grad f$ of a continuously differentiable
function $f$ such that, from any approximate fixed point of
projected gradient descent, we can recover a solution to the
original \EOL{} instance in polynomial time.
The central observation behind our construction is that
\emph{computing the difference between two neighboring values
of a potential can be easy even when computing either value
individually is hard}.

\paragraph{The target vector field.}
We start from the two-dimensional discrete Brouwer reduction
of \citet{cd}. Given an \EOL{} instance, this reduction produces
a coloring of a sufficiently fine grid on the unit square with
three colors, such that every square containing all three colors
reveals a solution to the original instance. We associate a
vector with each color and interpolate these vectors affinely
to obtain a continuous piecewise affine vector field.

For any fixed $\eps<1/2$, we place the colored square inside
$[a,1-a]^2$, where $\eps<a<1/2$, and extend the vector field
to the surrounding region. The resulting target vector field
$\vV$ satisfies two important properties
(Lemma~\ref{lem:target}). First, unless the corresponding
colored square is trichromatic, we have
$\norm{\vV(\vu)}\geq 4/3$. Second, every nonzero component of
$\vV(\vu)$ has a sign ensuring that a sufficiently large step
in the opposite direction moves the corresponding coordinate
by more than $\eps$, even after projection.

If $\vV$ were the gradient of a function, these properties
would essentially establish the desired hardness result.
However, $\vV$ need not be conservative. In particular, its
integral along a closed curve can be nonzero, whereas the
integral of a gradient along every closed curve must vanish.
The main technical challenge is therefore to construct a
gradient field that closely follows $\vV$, while allowing
large deviations only at points that already reveal a
solution to the original \EOL{} instance.

\paragraph{Constructing the potential along an edge.}
To understand our approach, consider a horizontal edge of
length $h$ along which the desired first component of the
gradient is approximately $A$. We would like the potential
to have slope $A$ along this edge while taking value zero
at both endpoints. Clearly, this is impossible for a
nonzero constant slope.

Our solution is to divide the edge into $N=2^n$ equal
intervals, one for each vertex of the original \EOL{} graph,
and allow the slope to deviate from $A$ on intervals
corresponding to solutions. Let
$a_v=\deg^-(v)-\deg^+(v)$. Since vertex $0$ is a known
source, we have $\sum_{v\ne0}a_v=1$. Define
\[
    H(i)=\frac{i}{N}-\sum_{1\leq v<i}a_v,
    \qquad 0\leq i\leq N .
\]
Assign potential value $hAH(i)$ to the $i$th division point
and interpolate linearly between consecutive points.
By construction, $H(0)=H(N)=0$. Moreover, on the $i$th
interval the slope is
\[
    AN\bigl(H(i+1)-H(i)\bigr)=A
\]
whenever $i$ is not a solution to the \EOL{} instance.
Thus the potential returns to zero at the end of the edge,
and every interval on which the slope differs from the
desired one identifies a solution.

Importantly, although evaluating $H(i)$ involves a sum
over potentially exponentially many vertices, computing
$H(i+1)-H(i)$ requires only the predecessor and successor
of a single vertex.

\paragraph{Extending the potential inside a square.}
The next challenge is to extend these one-dimensional
constructions to the entire domain. We partition the domain
into squares of side $h$ and subdivide each square into
$N^2$ smaller squares of side $s=h/N$.

Suppose first that the desired vector field is constant
and equal to $(A,B)$ throughout a square. We could then
assign to each fine-grid vertex $(i,j)$ the potential value
\[
                     P_{ij}=h\bigl(AH(i)+BH(j)\bigr).
\]
The horizontal and vertical differences of these values
give precisely the desired slopes whenever the corresponding
indices are not solutions. However, the target vector field
varies across the domain, and neighboring squares must
assign identical potential values to their common edge.
Consequently, we must allow different coefficients on
opposite sides of each square.

To achieve this, we construct a table $K$ whose top row
equals $H$ and whose other three sides are zero.
A natural candidate would be $K(i,j)=(j/N)H(i)$.
However, its vertical difference would equal $H(i)/N$,
requiring us to evaluate the entire sum defining $H(i)$.

Instead, we construct $K$ by accumulating the contributions
of the directed edges of the original \EOL{} graph one row
at a time. Moving up one row introduces at most one new
edge, while moving one column to the right changes only
the contributions of the edges incident to the corresponding
vertex and the contribution of the known source.
Lemma~\ref{lem:table} establishes that both neighboring
differences of $K$ are bounded by a constant and can be
computed with a constant number of evaluations of the
predecessor and successor circuits.

Let $A,A'$ denote the desired horizontal coefficients on
the bottom and top sides, respectively, and let $B,B'$
denote the desired vertical coefficients on the left and
right sides. We define
\[
\begin{aligned}
    P_{ij}=h\bigl(AH(i)+BH(j)
                 +(A'-A)K(i,j)+(B'-B)K(j,i)\bigr).
\end{aligned}
\]
The two additional terms adjust the potential on the top
and right sides independently, leaving the other two sides
unchanged. Consequently, adjacent squares agree on their
common edge, and affine interpolation on the two triangles
of every fine square produces a globally continuous
piecewise affine potential $P$.

\paragraph{Controlling the gradient.}
The additional terms in the definition of $P_{ij}$ also
affect the gradient inside the square. Since the spacing
between consecutive vertices is $h/N$, computing a slope
from a potential difference introduces a factor of $N$.
We compensate for this factor by choosing $h$ sufficiently
small that the variation of $\vV$ within every coarse square
is at most $1/(64N)$. This requires only polynomially many
bits to represent the grid coordinates.

Lemma~\ref{lem:direction} establishes that the slope $\vb$
of either triangle in a fine square with column label $i$
and row label $j$ satisfies
\[
\begin{aligned}
    i\text{ is not a solution}
    &\quad\Longrightarrow\quad
    |b_1-V_1(\vu)|\leq 1/16,\\
    j\text{ is not a solution}
    &\quad\Longrightarrow\quad
    |b_2-V_2(\vu)|\leq 1/16,
\end{aligned}
\]
for every $\vu$ within distance $h$ of the corresponding
coarse square. Moreover, both components of $\vb$ can be
computed exactly in polynomial time from the address of
the fine square.

\paragraph{Obtaining a continuous gradient.}
Although $P$ is continuous, its gradient may be discontinuous
across triangle boundaries. To obtain a continuously
differentiable objective, we average the potential along
a short diagonal segment. Specifically, we define
\[
    f(\vu)=\int_0^1 P(\vu+\theta\vw)\,d\theta,
    \qquad \vw=(s/2,s/2).
\]
The direction of this segment is chosen so that it is
parallel to none of the triangle edges.
Lemma~\ref{lem:average} establishes that $f$ is continuously
differentiable and piecewise quadratic, with
\[
    \grad f(\vu)=\int_0^1\grad P(\vu+\theta\vw)\,d\theta.
\]
Thus the resulting field is conservative by construction.
Furthermore, the averaging segment intersects at most four
fine squares for a positive amount of time. Its gradient
can therefore be expressed as a weighted sum of a constant
number of triangle slopes, where each weight is the fraction
of the segment contained in the corresponding triangle.

\paragraph{Implementing the gradient by a linear circuit.}
The preceding construction defines the desired function
mathematically. It remains to construct a polynomial-size
linear arithmetic circuit computing its gradient exactly.
The main difficulty is that identifying the square containing
a point requires extracting its grid address, an operation
that is discontinuous.

Following the interpolation approach of \citet{kppy}, we
partition the fine squares into four classes according to
the parities of their row and column indices. The averaging
segment can spend positive time in at most one square of
each class. Moreover, whenever a square contributes to the
average, its address can be extracted reliably using
continuous linear arithmetic gates. Whenever the address
extraction becomes unreliable, the contribution of the
entire class is already zero.

Lemma~\ref{lem:circuit} exploits this observation to construct
a polynomial-size linear arithmetic circuit computing
$\grad f$ exactly at every point of the domain. In particular,
the circuit never needs to evaluate $H$, $K$, $P$ or $f$.

\paragraph{Decoding an approximate fixed point.}
Finally, given a point $\vu$ satisfying
$\gap_{\vG}(\vu)\leq\eps$, where $\vG=\grad f$, we first
inspect the corresponding square of the Brouwer coloring.
If it is trichromatic, we immediately recover a solution.
Otherwise, we inspect the row and column labels of the
at most four fine squares visited by the averaging segment.

Suppose that none of these labels is a solution.
By Lemma~\ref{lem:direction}, every triangle slope
contributing to the average is close to the \emph{same}
vector $\vV(\vu)$. Consequently, averaging cannot cause
cancellation of a large component, and
\[
    \norm{\vG(\vu)-\vV(\vu)}\leq 1/16.
\]
Since $\norm{\vV(\vu)}\geq4/3$, some component of $\vG(\vu)$
has magnitude greater than one and the same sign as the
corresponding component of $\vV(\vu)$. The boundary
properties of the target field then imply that the
projected gradient step moves this coordinate by more
than $\eps$, a contradiction.

Lemma~\ref{lem:decode} formalizes this argument and also
establishes that the constructed gradient points strictly
outward on every face of the unit square. This completes
the reduction.

\paragraph{End-of-Line without cycles.}
Finally, we turn to the discrete setting and investigate
whether the existence of a succinct potential makes
\EOL{} computationally easier. Our reduction exploits
the fact that verifying a candidate solution requires
only a constant number of circuit evaluations. This
allows us to succinctly encode an exhaustive search
as an exponentially long path, with each step testing
a single candidate.

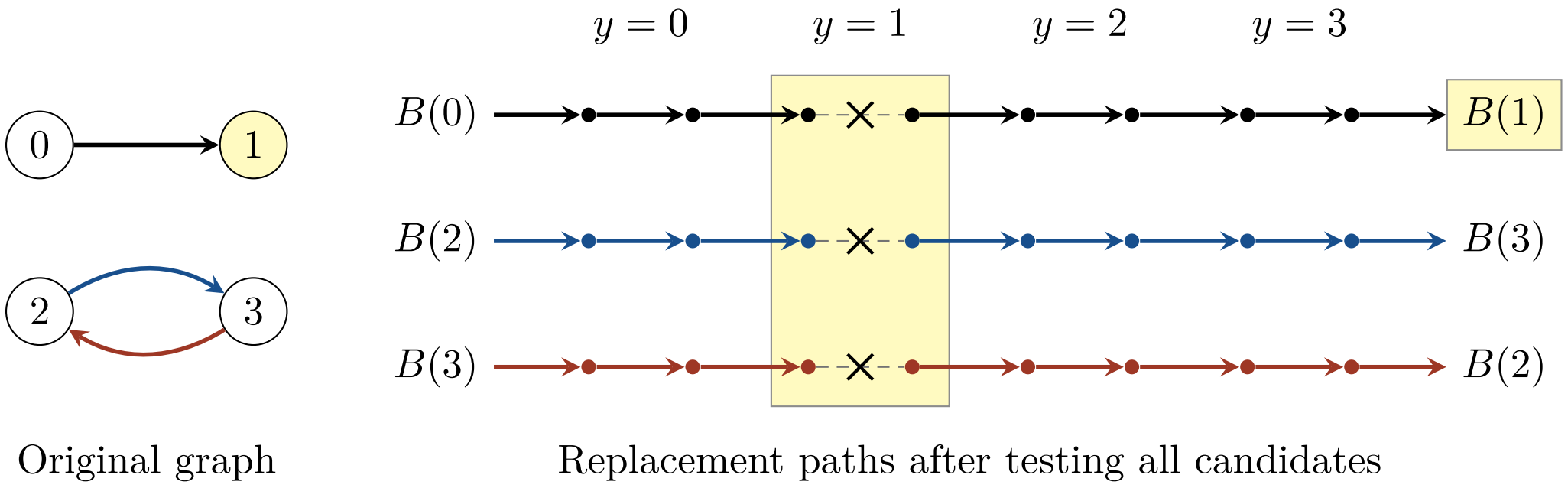
\begin{figure}[t]
\centering
\definecolor{scanblue}{RGB}{24,79,141}
\definecolor{scanred}{RGB}{158,55,37}
\begin{tikzpicture}[x=1cm,y=1cm,font=\small,>=stealth,
  route/.style={->,line width=1.05pt},
  vertex/.style={circle,draw,inner sep=0pt,minimum size=5.8mm},
  dot/.style={circle,fill,inner sep=0pt,minimum size=3.6pt}]
\node[vertex] (u0) at (0,1.92) {$0$};
\node[vertex,fill=yellow!30] (u1) at (1.85,1.92) {$1$};
\node[vertex] (u2) at (0,.48) {$2$};
\node[vertex] (u3) at (1.85,.48) {$3$};
\draw[route] (u0) -- (u1);
\draw[route,scanblue] (u2) to[bend left=32] (u3);
\draw[route,scanred] (u3) to[bend left=32] (u2);
\node at (.925,-.83) {Original graph};
\begin{scope}[shift={(4.15,0)}]
  \filldraw[fill=yellow!30,draw=black!45,thin] (2.18,-.34) rectangle (3.72,2.52);
  \foreach \j in {0,1,2,3}{
    \node at (1.05+1.9*\j,2.94) {$y=\j$};
  }
  \foreach \u/\v/\height/\ink in {0/1/2.18/black,2/3/1.09/scanblue,3/2/0/scanred}{
    \begin{scope}[shift={(0,\height)}]
      \node[anchor=east] (start) at (-.22,0) {$B(\u)$};
      \ifnum\v=1
  \node[anchor=west,fill=yellow!30,draw=black!45,thin]
    (end) at (8.02,0) {$B(\v)$};
\else
  \node[anchor=west] (end) at (8.02,0) {$B(\v)$};
\fi
      \foreach \j in {0,1,2,3}{
        \node[dot,\ink] (a\j) at (.60+1.9*\j,0) {};
        \node[dot,\ink] (c\j) at (1.50+1.9*\j,0) {};
      }
      \draw[route,\ink] (start) -- (a0);
      \foreach \j/\k in {0/1,1/2,2/3}
        \draw[route,\ink] (c\j) -- (a\k);
      \foreach \j in {0,2,3}
        \draw[route,\ink] (a\j) -- (c\j);
      \draw[route,\ink] (c3) -- (end);
      \draw[black!55,densely dashed] (a1) -- (c1);
      \draw[line width=.8pt] (2.84,-.11) -- (3.06,.11)
                             (2.84,.11) -- (3.06,-.11);
    \end{scope}
  }
  \node at (3.9,-.83) {Replacement paths after testing all candidates};
\end{scope}
\end{tikzpicture}
\caption{Each edge of the graph on the left is replaced by a path
that tests the candidates $0,1,2,3$ in order. The unique solution
$y=1$ breaks every path at the
same position (shaded). Each crossed-out edge leaves a sink on
its left and a source on its right, both encoding the original solution.
Repeated labels $B(v)$ denote the same vertex.}
\label{fig:cycle-scan}
\end{figure}

The key idea is to replace every directed edge of the
original graph with such a path and break it whenever
a solution is encountered, as illustrated in
Figure~\ref{fig:cycle-scan}. Each break creates two new
endpoints, both encoding the corresponding solution.
Since \EOL{} is total, every replacement path is broken
at least once, thereby eliminating all directed cycles. Moreover, by enumerating the candidates in the same
order along every path, we ensure that any fixed solution
determines a common breaking point across all paths.
This allows us to establish the existence of a
strictly increasing potential without requiring the
reduction itself to find a solution.

We also present an alternative reduction that eliminates
all directed cycles while establishing a bijection between
the endpoints of the original and transformed graphs.
This stronger guarantee may be of independent interest.

\subsection{Related work}

\paragraph{Stationarity and access to the objective.}
The distinction between a step and the information needed to certify
progress also appears in algorithms for nonconvex optimization.
For example, \citet{carmon} exploit a direction of negative curvature
by comparing objective values on its two sides. With known smoothness
parameters, the restarted accelerated method of
\citet{lilin} uses gradients and distances between iterates.
Our question concerns the complexity of finding \emph{any} stationary
point from only the circuit describing the gradient.

Two results help isolate the roles of the domain and the objective.
In the constrained setting, \citet{fghs} obtain $\CLS$-completeness with both the potential and gradient
circuits. In the unconstrained
case, \citet{hz} obtain
$\PLS$-completeness for approximate stationarity of smooth bounded
objectives given access to both values and gradients. Our work shows that in the constrained setting, withholding
access to the objective renders the problem $\PPAD$-complete.

When the dimension is part of the input, even explicit low-degree
objectives can capture $\CLS$. \citet{br} relate gradient descent on
degree-five polynomials to Nash equilibria of congestion games.
\citet{fghsqp} prove $\CLS$-completeness for KKT points of quadratic
programs on the hypercube. 
Further restrictions include bilinear objectives \citep{apy}, unary coefficients \citep{dfi}, and Hessians with exactly two negative eigenvalues \citep{kpp}.
In our planar construction each piece is quadratic, but there can be exponentially many pieces and only the gradient is given.

\paragraph{Directed paths and potentials.}
In End-of-Metered-Line \citep{hy} the potential increases by one along
every edge. \citet{fgms} show its equivalence to End-of-Potential-Line,
which permits any strict increase. \citet{goos} establish
$\EOPL=\PPAD\cap\PLS$. Both formulations supply a circuit that
lets the algorithm check the increase locally.
\citet{wang} eliminates cycles by scanning all candidate
answers. In Theorem~\ref{thm:acyclic} we synchronize these scans and
show that a single answer determines a small potential circuit.
Theorem~\ref{thm:acyclic-bijection} preserves
the number of paths, a different requirement from the unique-line
restriction of \citet{fgms}.

\paragraph{Planar fixed points and circuit constructions.}
We start from the planar discrete fixed point reduction of \citet{cd}.
The work of \citet{mehta} and the constant-accuracy result of
\citet{dfs} connect this problem to two-dimensional linear circuits.
The reduction of \citet{fghs} interpolates objective values and gradients
at grid vertices using bicubic polynomials. Here all \emph{coarse}
vertices have value zero. Differences between neighboring heights
on the finer grid determine the slopes. Our circuit draws on the
sampling techniques of \citet{dgp,cdt} and the exact interpolation
construction of \citet{kppy}. We group squares by the parities of
their indices and compute their contributions to the average exactly.
An approximation of a gradient field need not itself be a gradient.

\paragraph{Convergence and computation.}
The convergence argument fits the theory of descent for semialgebraic
functions \citep{abs}. We give a direct proof for piecewise quadratics.
In game dynamics, \citet{bpp} show that an efficient
Nash update together with an efficient integer Lyapunov function would
imply $\PPAD=\CLS$ in their model of bounded encodings and finite
arrival. \citet{wang} constructs a continuous piecewise
affine update on the original mixed-strategy space of a rational
bimatrix game whose iterates converge to a Nash equilibrium from every
real initial profile. Theorem~\ref{thm:pure} obtains an additional
property, zero circulation of the displacement, on a different state
space. We encode the search problem on the square and decode a
solution from a fixed point. This does not give a gradient dynamic
on the game's own strategy space.

\paragraph{Min--max optimization.}
The closest result in dimension two is due to \citet{kpsz}. They
reduce End-of-Potential-Line to approximate fixed points of gradient
descent--ascent with one variable per player, obtaining $\CLS$-hardness
when both the payoff and its gradient can be evaluated. Corollary~\ref{cor:mm}
starts from unrestricted \EOL{} and supplies just the partial derivatives.
In higher dimensions, \citet{dsz} prove hardness with coupled constraints,
strengthened by \citet{bccf}. \citet{bc} establish $\PPAD$-hardness
for product constraints. For quadratic payoffs, \citet{apsysym} study
symmetric solutions, and \citet{apsy} and \citet{bcch} establish
hardness of first-order stationarity for multilinear quadratics.

\paragraph{Recovering and recognizing a potential.}
The connection between integration and counting is classical in computable analysis \citep{friedman,ko}.
Our first reduction extracts a count from a single edge of the
conservative embedding. Our second uses an iterated tent map, familiar
from depth separation \citep{tel,cnp}, and gives each satisfying
assignment the same integral. There is also a distinction between
checking a proposed objective against a supplied gradient
\citep{fghs} and deciding whether \emph{any} compatible
objective exists. Theorem~\ref{thm:rec} addresses the latter.


\Needspace{12\baselineskip}
\section{A conservative embedding of End-of-Line}\label{sec:main}

We prove Theorem~\ref{thm:main}. The reduction starts with an arbitrary
\EOL{} instance, possibly with cycles. Two objects will come from this
same instance. A planar coloring specifies the direction in which the
gradient should point. A table of signed edge counts determines
where the gradient can deviate from this direction. At an approximate
fixed point, either the colors or the labels of the nearby table
entries will reveal an endpoint. Throughout this section
$\norm{\cdot}$ denotes the sup norm, and distances between points and
sets are taken in this norm unless indicated otherwise.

\subsection{Stationarity and membership}\label{sec:membership}

On a closed box, $C^1$ means that the function is continuous and
its interior partial derivatives extend continuously to the boundary.
Write $\clip(t)=\min\{1,\max\{0,t\}\}$. The projection $\Pi$ onto
$[0,1]^2$ applies $\clip$ to each coordinate. For any step size
$\gamma>0$, the equality $\vu=\Pi(\vu-\gamma\vG(\vu))$ is equivalent to
\[
  G_i(\vu)=0\ \text{if }0<u_i<1,\qquad
  G_i(\vu)\ge0\ \text{if }u_i=0,\qquad
  G_i(\vu)\le0\ \text{if }u_i=1 .
\]
Indeed, clipping can return an interior coordinate only if the
argument already equals that coordinate. It returns $0$ or $1$
precisely when the argument is at most $0$ or at least $1$, respectively.
Thus strict outward signs force every fixed point to be an interior
zero of $\vG$.

For $\vG=\grad f$ these conditions are precisely the KKT conditions
$\vzero\in \vG(\vu)+N_{[0,1]^2}(\vu)$, where the outward normal cone is
\[
   N_{[0,1]^2}(\vu)=
   \{\vv\in\R^2:\vv^\top(\vp-\vu)\le0\ \text{for all }\vp\in[0,1]^2\}.
\]
For each $\vv$ in this cone, $\Pi(\vu+\vv)=\vu$. Nonexpansiveness
of projection and the inequality $\norm{\vx}\le\|\vx\|_2$ give
\[
 \gap_{\vG}(\vu)
 =\norm{\Pi(\vu+\vv)-\Pi(\vu-\vG(\vu))}
 \le \|\vv+\vG(\vu)\|_2.
\]
Taking the infimum over $\vv$ and using $\vzero\in N_{[0,1]^2}(\vu)$ yields
\[
 \gap_{\vG}(\vu)\le
 \dist_2(\vzero,\vG(\vu)+N_{[0,1]^2}(\vu))\le\|\vG(\vu)\|_2.
\]
Coordinatewise clipping also gives $\gap_{\vG}(\vu)\le\norm{\vG(\vu)}$.
Finally, if $\vG(\vu)^\top(\vp-\vu)\ge-\xi$ for every $\vp\in[0,1]^2$,
set $\vp=\Pi(\vu-\vG(\vu))$. The projection inequality
$(\vu-\vG(\vu)-\vp)^\top(\vu-\vp)\le0$ implies
\[
  \gap_{\vG}(\vu)^2\le\|\vu-\vp\|_2^2
  \le \vG(\vu)^\top(\vu-\vp)\le\xi.
\]
In particular, hardness for~\eqref{eq:goal} implies hardness for these
tests at tolerance $\eps$ (and $\xi=\eps^2$ for the last test)
on the outward instances we construct.

\paragraph{Membership in $\PPAD$.}
The circuit for $\vT_{\vG}(\vu)=\Pi(\vu-\vG(\vu))$ consists of
linear arithmetic gates and maps the square to itself. By
$\mathsf{LinearFIXP}=\PPAD$ \citep{ey}, an exact fixed point can
be found in $\PPAD$. This suffices at every tolerance and does not
require the promise that $\vG$ is a gradient.

For completeness, even if a particular fixed point has irrational
coordinates, there is one of polynomial encoding length. At that
point choose an input attaining the minimum or maximum at each
such gate, breaking ties arbitrarily. Introduce a variable for every
gate value. For a minimum with chosen input $a$ and other input $b$,
impose the equality of the output to $a$ and the inequality $a\le b$.
For a maximum impose $a\ge b$ instead. Include the affine equations
of the other gates, the box constraints and the equations identifying
the final outputs with the two inputs. The resulting rational polytope
contains the chosen computation. It is bounded because the input is
bounded and the equalities determine all gate values in order.
At a vertex, linearly independent tight constraints determine all
variables. After clearing denominators row by row, their integer
coefficients have polynomial bit length. For $r$ variables and
coefficients of magnitude at most $2^b$, every determinant in
Cramer's rule has magnitude at most $r!\,2^{br}$. Thus this vertex
has polynomial bit length, and its input coordinates give an exact
fixed point since all gate choices satisfy their defining inequalities.

\subsection{The planar field to be embedded}\label{sec:target}

Fix an \EOL{} instance on the labels $\{0,\ldots,N-1\}$, where
$N=2^n$ and $n\ge1$. There is an edge $u\to v$ if $u\ne v$,
$\mathsf{Succ}(u)=v$ and $\mathsf{Pred}(v)=u$. Each vertex has at most
one incoming and one outgoing edge. The known source $0$ has indegree zero and
outdegree one. We seek a label $v\ne0$ whose indegree and outdegree
differ, that is, another source or a sink. We call such a label an
\emph{answer}. The neighbor circuits let us test whether a given
label is an answer with a constant number of evaluations. Isolated
vertices are excluded. Section~\ref{sec:acyclic} gives the full
circuit conventions.

\paragraph{A planar coloring.}
We invoke the two-dimensional discrete Brouwer reduction of
\citet{cd}, in the grid formulation of \citet[Definition~3]{dfs}.
In polynomial time it gives a Boolean coloring circuit on
$\{0,\ldots,M\}^2$, with $M=2^m-1$ and $m$ polynomially bounded
in the input length. A square with vertices
$(r+i,t+j)$, $i,j\in\{0,1\}$, is \emph{trichromatic} if its
four vertices collectively have all three colors. From any such
square we can recover an answer to the original instance in
polynomial time. The left side has color $1$, the bottom side
except the origin has color $2$, and the remaining boundary
vertices have color $3$. We can set the origin to color $1$ if
necessary. Its only incident square already has a vertex of color
$1$ and one of color $2$, so this cannot create a new trichromatic
square.

Divide both grid coordinates by $M$ and split each square along
the diagonal from the upper left to the lower right. Assign to
the three colors the vectors
\[
   \vq_1=(-1,0),\qquad \vq_2=(0,-1),\qquad \vq_3=(1,1).
\]
Let $W\colon[0,1]^2\to\R^2$ agree with these vectors at the
vertices and be affine on each triangle. Two adjacent triangles
agree along their common edge, since they interpolate the same two
endpoint values. In particular $W$ is continuous. To evaluate
$W(\vx)$ at a rational point, locate a square containing $M\vx$ in
the integer grid. If the fractional coordinates in this square
are $(x,y)$ with $x+y\le1$, the weights on the lower left, lower
right and upper left vertices are $1-x-y,x,y$. Otherwise the
weights on the upper right, upper left and lower right vertices
are $x+y-1,1-x,1-y$. At an outer boundary choose the last square
when a coordinate equals $M$. This evaluation needs only three
calls to the coloring circuit and rational arithmetic.

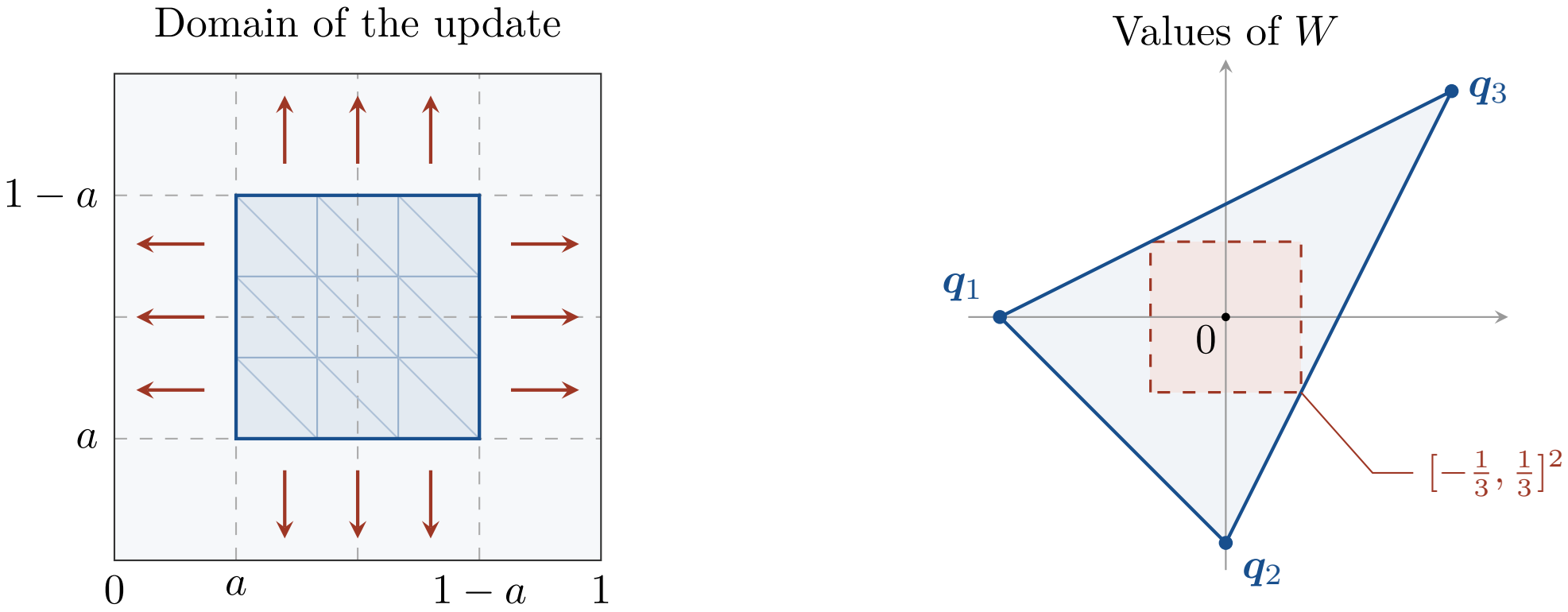
\begin{figure}[tbp]
\centering
\begin{tikzpicture}[font=\small,>=stealth]
\begin{scope}[x=4.05cm,y=4.05cm]
  \fill[pathblue!4] (0,0) rectangle (1,1);
  \fill[pathblue!12] (.25,.25) rectangle (.75,.75);
  \foreach \i in {1,2,3}{
    \draw[gray!65,thin,dashed] ({\i/4},0)--({\i/4},1)
       (0,{\i/4})--(1,{\i/4});
  }
  \foreach \i in {0,1,2}{
    \draw[pathblue!45] ({.25+\i/6},.25)--({.25+\i/6},.75)
                          (.25,{.25+\i/6})--(.75,{.25+\i/6});
    \foreach \j in {0,1,2}
       \draw[pathblue!35] ({.25+\i/6},{.25+(\j+1)/6})--++({1/6},{-1/6});
  }
  \draw[pathblue,thick] (.25,.25) rectangle (.75,.75);
  \draw[black!80] (0,0) rectangle (1,1);
  \foreach \v in {.35,.5,.65}{
    \draw[->,pathred,thick] (.185,\v)--(.045,\v);
    \draw[->,pathred,thick] (.815,\v)--(.955,\v);
    \draw[->,pathred,thick] (\v,.185)--(\v,.045);
    \draw[->,pathred,thick] (\v,.815)--(\v,.955);
  }
  \node[below] at (0,0) {$0$};
  \node[below] at (.25,0) {$a$};
  \node[below] at (.75,0) {$1-a$};
  \node[below] at (1,0) {$1$};
  \node[left] at (0,.25) {$a$};
  \node[left] at (0,.75) {$1-a$};
  \node[above=3pt] at (.5,1) {Domain of the update};
\end{scope}
\begin{scope}[shift={(9.25cm,2.025cm)},x=1.88cm,y=1.88cm]
  \fill[pathblue!6] (-1,0)--(0,-1)--(1,1)--cycle;
  \fill[pathred!12] (-.33333,-.33333) rectangle (.33333,.33333);
  \draw[pathred,dashed,semithick] (-.33333,-.33333) rectangle (.33333,.33333);
  \draw[gray!80,->] (-1.14,0)--(1.25,0);
  \draw[gray!80,->] (0,-1.12)--(0,1.14);
  \draw[thick,pathblue] (-1,0)--(0,-1)--(1,1)--cycle;
  \foreach \x/\y/\i/\pos in {-1/0/1/above left,0/-1/2/below right,1/1/3/right}{
    \fill[pathblue] (\x,\y) circle (1.65pt);
    \node[pathblue,\pos] at (\x,\y) {$\vq_{\i}$};
  }
  \fill (0,0) circle[radius=1pt];
  \node[below left,inner sep=2pt] at (0,0) {$0$};
  \draw[pathred,thin] (.3333,-.3333)--(.65,-.69)--(.83,-.69);
  \node[anchor=west,text=pathred,font=\footnotesize] at (.82,-.69) {$[-\frac13,\frac13]^2$};
  \node[above=3pt] at (0,1.077) {Values of $W$};
\end{scope}
\end{tikzpicture}
\caption{Left, the colored square in the $\vu$ coordinates for $D=2$.
The arrows show the signs of the normal components of $\mat J\vV$.
Right, when a color is missing, $W$ lies on a side of the triangle
of color vectors. No side meets the interior of the dashed square.}
\label{fig:target}
\end{figure}

\paragraph{Leaving room for projection.}
For minimization put $\mat J=\mat{Id}_2$. We also allow
$\mat J=\diag(1,-1)$ for Corollary~\ref{cor:mm}. In either case
$\mat J^2=\mat{Id}_2$ and $\mat J$ preserves both norms. Given
$0\le\eps<1/2$, choose the least power of two $D\ge2$ for which
\[
                  a=\frac{1-1/D}{2}>\eps.
\]
For instance, $D=2$ works for $\eps=1/64$. Such a $D$ exists
because $1-2\eps>0$, and its bit length is polynomial in the
encoding length of $\eps$. Write $\one=(1,1)$. For $\vu\in[-1,2]^2$
define
\begin{equation}\label{eq:target}
    \vz=D(\vu-\tfrac12\one)+\tfrac12\one,\qquad
    \vV(\vu)=4\mat J\bigl(W(\Pi\vz)+\vz-\Pi\vz\bigr).
\end{equation}
The change of coordinates maps $[a,1-a]^2$ onto the colored square
(Figure~\ref{fig:target}).
The extra space around $[0,1]^2$ in the $\vu$ coordinates lets us
average across its boundary. Our aim is to construct a gradient $\vG_{\mat J}$ close to $\vV$
away from regions where we can find an answer. The step will
subtract $\mat J\vG_{\mat J}$. The next lemma explains the scale
factor $4$ and the margin $a$. Unless we can decode an answer from
the colors, some component of $\mat J\vV$ has magnitude at least
$4/3$, and a step in the opposite direction has room to move by
more than $\eps$ before projection stops it.

\begin{lemmabox}
\begin{lemma}\label{lem:target}
The field $\vV$ is $L$-Lipschitz in the sup norm on $[-1,2]^2$ for
$L=32(M+1)D$. For any $\vu\in[0,1]^2$, if a grid square containing
$\Pi\vz$ is not trichromatic, then $\norm{\vV(\vu)}\ge4/3$.
For $\ell\in\{1,2\}$,
\[
 \begin{aligned}
    u_\ell\le a &\ \Longrightarrow\
       (\mat J\vV(\vu))_\ell\le 4D(u_\ell-a)\le0,\\
    u_\ell\ge 1-a &\ \Longrightarrow\
       (\mat J\vV(\vu))_\ell\ge 4D(u_\ell-(1-a))\ge0 .
 \end{aligned}
\]
\end{lemma}
\end{lemmabox}

\begin{proof}
Along a horizontal or vertical edge of a triangle each component
of $W$ changes by at most $2$ over length $1/M$. The two partial
derivatives of each component on a triangle thus have magnitude at most
$2M$. For points in the same triangle this gives a sup-norm
Lipschitz bound $4M$. Splitting a segment at the triangle boundaries
gives the same bound on the whole square, since the lengths of its
collinear parts add up to its length. Both $\Pi$ and the map
$\vz\mapsto\vz-\Pi\vz$ are $1$-Lipschitz by coordinatewise inspection.
Equation~\eqref{eq:target} therefore gives the bound
$4D(4M+1)\le L$.

On the face $x_\ell=0$ we have $W_\ell(\vx)\le0$, and on
$x_\ell=1$ we have $W_\ell(\vx)\ge0$. This holds at the boundary
vertices by the color convention and between them by interpolation.
If $u_\ell\le a$, then $z_\ell=D(u_\ell-a)\le0$ and
$(\Pi\vz)_\ell=0$. Hence
\[
  (\mat J\vV(\vu))_\ell=4\bigl(W_\ell(\Pi\vz)+z_\ell\bigr)
  \le4D(u_\ell-a).
\]
If $u_\ell\ge1-a$, then $(\Pi\vz)_\ell=1$ and
$z_\ell-1=D(u_\ell-(1-a))\ge0$, giving the other inequality.
In particular, in each coordinate the two terms
$W(\Pi\vz)$ and $\vz-\Pi\vz$ have the same weak sign whenever
the second is nonzero. Thus
\[
                  \norm{\vV(\vu)}\ge4\norm{W(\Pi\vz)}.
\]

For a triangle containing $\Pi\vz$ in the indicated grid square,
let $\alpha_k$ be the sum of the interpolation weights of vertices
of color $k$. The weights are nonnegative, sum to one, and
\[
    W(\Pi\vz)=(\alpha_3-\alpha_1,\alpha_3-\alpha_2).
\]
If the square is missing a color, some $\alpha_k$ is zero.
When $\alpha_3=0$, the larger of $\alpha_1,\alpha_2$ is at least
$1/2$. When $\alpha_1=0$, a norm strictly below $1/3$ would imply
$\alpha_3<1/3$ and $\alpha_2<\alpha_3+1/3<2/3$, contradicting
$\alpha_2+\alpha_3=1$. The case $\alpha_2=0$ follows by interchanging
the coordinates. This proves $\norm{W(\Pi\vz)}\ge1/3$ and hence
the claimed bound.
\end{proof}

\subsection{A staircase with locally computable differences}\label{sec:staircase}

We first solve a one-dimensional problem. On an edge of length $h$,
we want a function that vanishes at both ends and has prescribed
slope $A$ except on intervals identifying answers. Divide the edge
into $N$ equal intervals, indexed from $0$ to $N-1$. If we assign
height $hAH(i)$ to division point $i$, the slope on interval $i$ is
\[
     \frac{hAH(i+1)-hAH(i)}{h/N}=AN\bigl(H(i+1)-H(i)\bigr).
\]
Thus we want $H(0)=H(N)=0$ and increments of $1/N$ at all labels
that are not answers. All horizontal edges will be read from left
to right and all vertical edges from bottom to top.

\paragraph{The heights on an edge.}
Let $a_v=\deg^-(v)-\deg^+(v)$. Each edge contributes once to each
degree sum, so $\sum_v a_v=0$. Since $a_0=-1$, it follows that
$\sum_{v=1}^{N-1}a_v=1$. For integers $0\le i\le N$ define
\begin{equation}\label{eq:prefix}
                H(i)=\frac{i}{N}-\sum_{1\le v<i}a_v .
\end{equation}
Both endpoint values are zero. Subtracting consecutive sums gives
\begin{equation}\label{eq:topdiff}
     N\Delta H(i):=N\bigl(H(i+1)-H(i)\bigr)=
     \begin{cases}
       1-N &\text{if $i$ is a sink},\\
       1+N &\text{if $i$ is a source other than $0$},\\
       1   &\text{otherwise}.
     \end{cases}
\end{equation}
In particular $\Delta H(0)=1/N$. This fact will ensure strict
outward signs even if other labels near the boundary are answers.

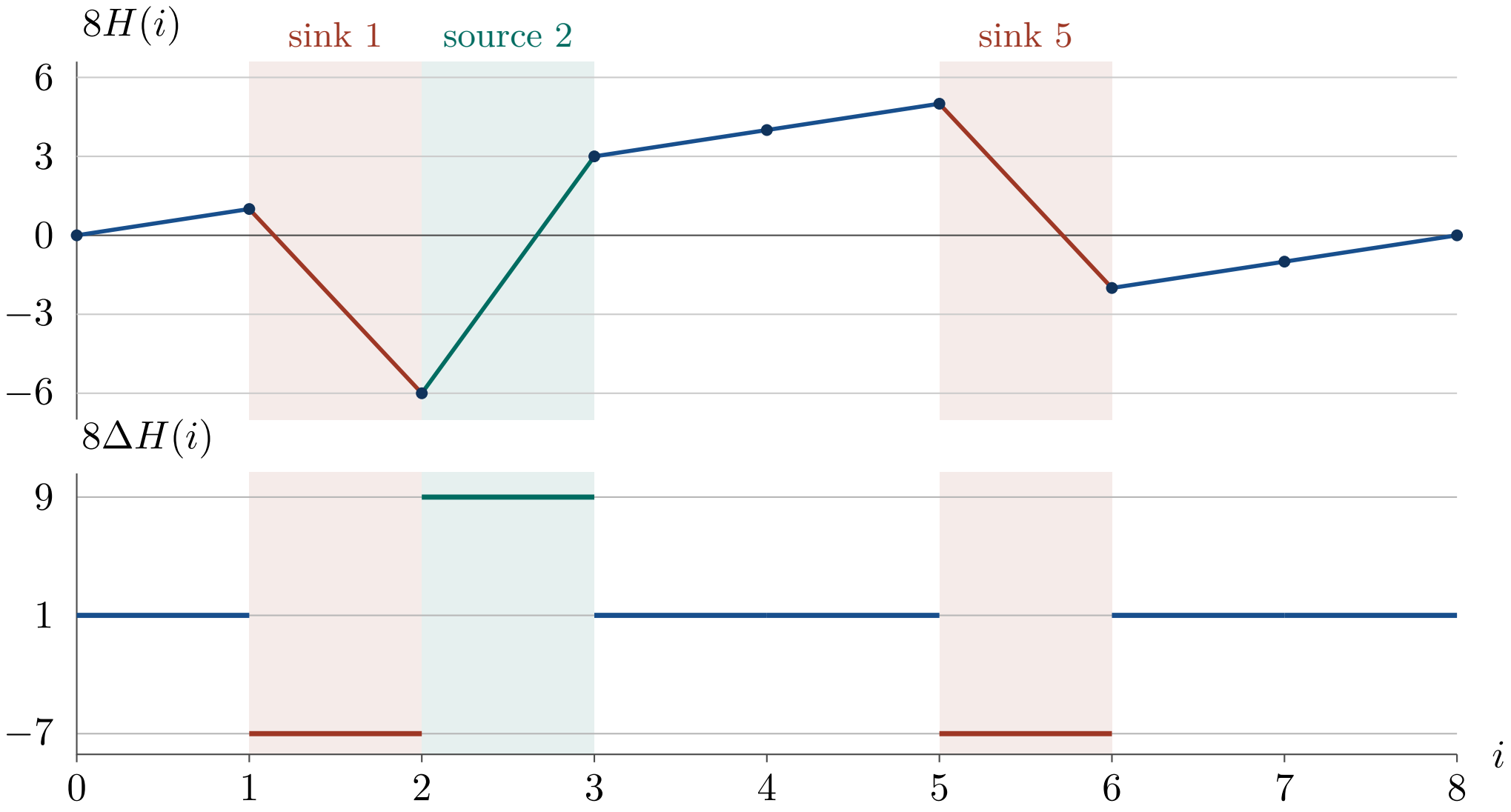
\begin{figure}[htbp]
\centering
\begingroup
\definecolor{Hsource}{RGB}{0,108,97}
\begin{tikzpicture}[x=1.54cm,y=.235cm,font=\small,>=stealth]
  \foreach \i/\col/\name in {1/pathred/sink,2/Hsource/source,5/pathred/sink}{
     \fill[\col!10] (\i,-7) rectangle ({\i+1},6.6);
     \fill[\col!10] (\i,-19.7) rectangle ({\i+1},-9);
     \node[text=\col,above,font=\footnotesize] at ({\i+.5},6.6)
            {\name\ $\i$};
  }
  \node[above,anchor=south west,inner sep=1.2pt] at (0,7) {$8H(i)$};
  \draw[black!70,thin] (0,6.6)--(0,-7) (0,0)--(8,0);
  \foreach \v in {-6,-3,0,3,6}{
    \ifnum\v=0\else\draw[black!20,thin] (0,\v)--(8,\v);\fi
    \node[left=2pt] at (0,\v) {$\v$};
  }
  \draw[pathblue,line width=1.05pt] (0,0)--(1,1)
      (3,3)--(5,5) (6,-2)--(8,0);
  \draw[pathred,line width=1.05pt] (1,1)--(2,-6) (5,5)--(6,-2);
  \draw[Hsource,line width=1.05pt] (2,-6)--(3,3);
  \foreach \i/\v in {0/0,1/1,2/-6,3/3,4/4,5/5,6/-2,7/-1,8/0}
    \fill[pathblue!65!black] (\i,\v) circle[radius=1.5pt];
  \begin{scope}[shift={(0,-15)},y=.132cm]
    \node[anchor=south west,inner sep=1pt] at (0,11.3) {$8\Delta H(i)$};
    \foreach \v in {-7,1,9}{
      \draw[black!28] (0,\v)--(8,\v);
      \node[left=2pt] at (0,\v) {$\v$};
    }
    \draw[black!70,thin] (0,10.6)--(0,-8.4)--(8,-8.4);
    \foreach \i/\v/\col in {0/1/pathblue,1/-7/pathred,2/9/Hsource,
             3/1/pathblue,4/1/pathblue,5/-7/pathred,6/1/pathblue,7/1/pathblue}{
      \draw[line width=1.3pt,\col] (\i,\v)--({\i+1},\v);
    }
    \foreach \i in {0,...,8}{
      \draw[black!70] (\i,-8.4)--++(0,-2pt);
      \node[below=1.5pt] at (\i,-8.4) {$\i$};
    }
    \node[right=5pt] at (8,-8.4) {$i$};
  \end{scope}
\end{tikzpicture}
\endgroup
\caption{The staircase for $N=8$ with edges $0\to1$ and $2\to5$.
The upper plot joins successive heights, scaled by $8$.
The lower plot shows the slope on each open interval $(i,i+1)$.
Only the three shaded intervals have slopes different from one.}
\label{fig:h-example}
\end{figure}

\paragraph{An example.}
Take $N=8$ and just the edges $0\to1$ and $2\to5$.
The two sinks reduce the corresponding increments by one each,
and the source $2$ increases its increment by one. The total
change is $8\cdot(1/8)-1-1+1=0$. Figure~\ref{fig:h-example}
shows how the resulting heights return to zero while the slope
retains its prescribed value on the other five intervals.

\paragraph{Extending the heights across a square.}
We need to change the coefficient of $H$ between two opposite
sides of a square without changing the values on the other two
sides. It would suffice to have a table $K(i,j)$ with $H$ on its
top row and zero on the other three sides. A linear interpolation
$K(i,j)=(j/N)H(i)$ would have these boundary values. Its vertical
difference, however, would be $H(i)/N$, which involves the entire
sum in~\eqref{eq:prefix}. We instead add the contributions of the
graph edges one row at a time.

\begin{figure}[tbp]
\centering
\begin{tikzpicture}[font=\small,>=stealth,x=.61cm,y=.415cm]
\foreach \offset in {0,12.4}{
 \begin{scope}[shift={(\offset,0)}]
   \foreach \i in {0,1,...,8}{
     \draw[black!15] (\i,0)--(\i,8) (0,\i)--(8,\i);
     \node[below=4pt,font=\footnotesize] at (\i,0) {$\i$};
   }
   \foreach \j in {0,2,3,8}
       \node[left=5pt,font=\footnotesize] at (0,\j) {$\j$};
   \node[below=4pt] at (8.85,0) {$i$};
   \node[left=5pt] at (0,9.1) {$j$};
   \foreach \i in {0,...,8}
     \foreach \j in {0,...,8}
       \fill[black!40] (\i,\j) circle[radius=1pt];
 \end{scope}
}
\node[above] at (4,9) {Contribution of $2\to5$};
\filldraw[fill=Dartmouth!10,draw=Dartmouth!60,rounded corners=1.5pt]
        (2.65,2.55) rectangle (5.35,8.45);
\foreach \i in {3,4,5}
 \foreach \j in {3,...,8}
       \fill[Dartmouth] (\i,\j) circle[radius=1.55pt];
\draw[pathblue,->,very thick] (1.95,6)--(2.94,6);
\draw[pathblue,->,very thick] (4.02,1.97)--(4.02,2.87);
\node[pathblue,above,fill=white,inner sep=.65pt,font=\footnotesize] at (2.24,6.37) {$+1$};
\node[pathblue,right,fill=white,inner sep=.65pt,font=\footnotesize] at (4.27,2.15) {$+1$};
\begin{scope}[shift={(12.4,0)}]
  \node[above] at (4,9) {The full table $8K(i,j)$};
  \foreach \i/\v in {0/0,1/1,2/-6,3/-5,4/-4,5/-3,6/-2,7/-1,8/0}{
    \foreach \j in {1,2}
        \node[fill=white,inner sep=.65pt,font=\scriptsize] at (\i,\j) {$\v$};
  }
  \foreach \i/\v in {0/0,1/1,2/-6,3/3,4/4,5/5,6/-2,7/-1,8/0}{
     \foreach \j in {3,4,...,7}{
        \node[fill=white,inner sep=.65pt,font=\scriptsize] at (\i,\j) {$\v$};
     }
     \node[fill=white,inner sep=.65pt,font=\scriptsize] at (\i,0) {$0$};
  }
  \filldraw[fill=pathblue!9,draw=pathblue!60,rounded corners=1.5pt] (-.35,7.53) rectangle (8.35,8.47);
  \foreach \i/\v in {0/0,1/1,2/-6,3/3,4/4,5/5,6/-2,7/-1,8/0}
     \node[text=pathblue,inner sep=.65pt,font=\scriptsize] at (\i,8) {$\v$};
  \draw[Dartmouth,rounded corners=1.5pt,thick] (2.65,2.55) rectangle (5.35,8.45);
\end{scope}
\end{tikzpicture}
\caption{Building $K$ for the graph in Figure~\ref{fig:h-example}.
Left, $2\to5$ adds one in columns $3,4,5$ starting at row $3$.
Right, after multiplication by $8$ the entries in these columns
increase by $8$ from row $2$ to row $3$. The highlighted top row
is $8H$.}
\label{fig:table}
\end{figure}
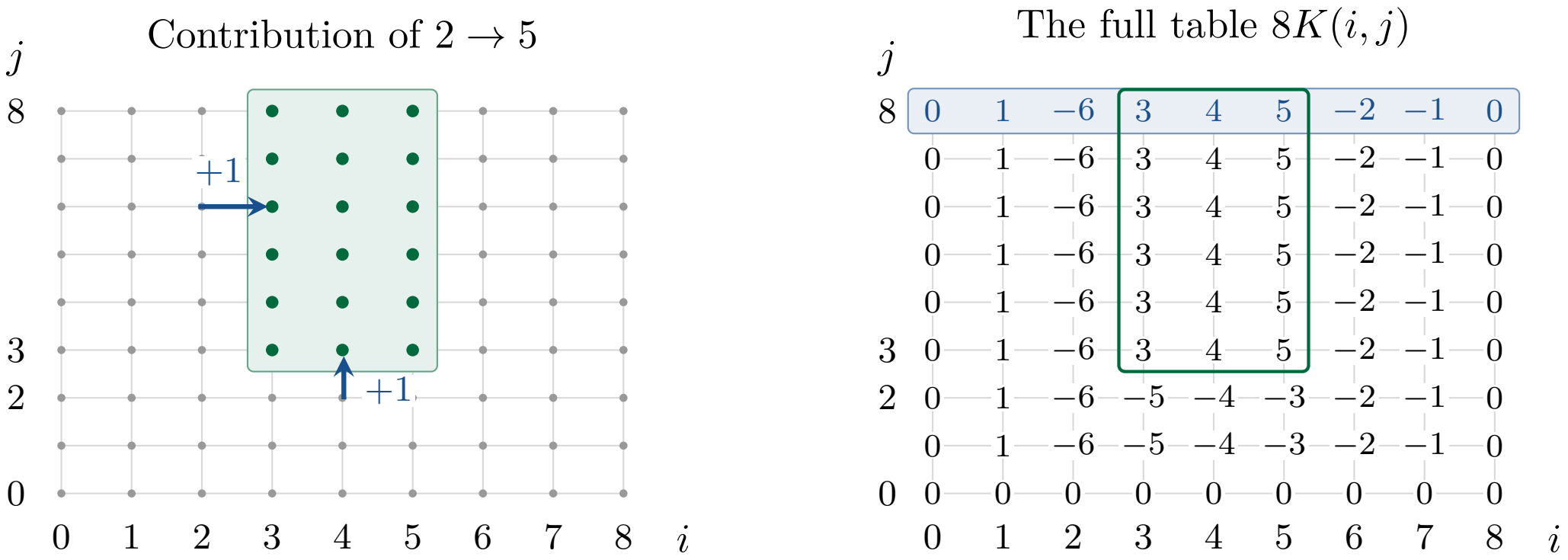

For an integer cut $i$ just before label $i$, give vertex $v>0$
weight one if it lies to the left of the cut and zero otherwise.
Spread the weight of the known source uniformly over the $N$
increments. In formulas, let
\[
       R_0(i)=\frac{i}{N},\qquad R_v(i)=\mathbf{1}\{v<i\}
       \quad (1\le v<N).
\]
Since $\sum_{u\to v}(R_u(i)-R_v(i))=-\sum_v a_v R_v(i)$,
this edge sum equals $H(i)$. Include only edges whose tails have
label less than $j$ to obtain the table
\begin{equation}\label{eq:table}
   K(i,j)=\sum_{\substack{u\to v\\u<j}}
                  \bigl(R_u(i)-R_v(i)\bigr),
         \qquad 0\le i,j\le N .
\end{equation}
For an edge $u\to v$ with $0<u<v$, the contribution is $1$ on the entries
with $u<i\le v$ and $j>u$, and zero elsewhere.
For an edge $u\to v$ with $0<v<u$, it is $-1$ on $v<i\le u$, $j>u$. The edge leaving
$0$ contributes $i/N-R_v(i)$ for $j>0$. Figure~\ref{fig:table}
illustrates how a single edge changes the table.

\Needspace{14\baselineskip}
\begin{lemmabox}
\begin{lemma}\label{lem:table}
For $0\le i,j\le N$ the table satisfies
\[
 K(i,0)=K(0,j)=K(N,j)=0,\qquad K(i,N)=H(i).
\]
Write $\Delta_1K(i,j)=K(i+1,j)-K(i,j)$ for $i<N$ and
$\Delta_2K(i,j)=K(i,j+1)-K(i,j)$ for $j<N$.
For all indices where the respective differences are defined,
\[
       |\Delta_1K(i,j)|\le2,\qquad |\Delta_2K(i,j)|\le1 .
\]
The three quantities $N\Delta H$, $N\Delta_1K$ and $N\Delta_2K$
are integers computable in polynomial time with a constant number
of evaluations of the two neighbor circuits.
\end{lemma}
\end{lemmabox}

\begin{proof}
At $i=0$ all weights are zero and at $i=N$ all weights are one.
In either case every edge contributes zero. The sum for $j=0$ is
empty, and at $j=N$ it includes all edges, so the boundary identities
follow.

When we increase $j$ by one, the only new summand can be the edge
leaving $j$. Thus
\begin{equation}\label{eq:delta2}
   \Delta_2K(i,j)=
   \begin{cases}
      R_j(i)-R_v(i) &\text{if $j\to v$},\\
      0 &\text{if $j$ has no successor}.
   \end{cases}
\end{equation}
The weights lie in $[0,1]$, which proves the second bound.

Increasing $i$ by one changes $R_0$ by $1/N$.
For $v>0$, the difference $R_v(i+1)-R_v(i)$ equals one if $v=i$
and zero otherwise. The edge from $0$ is present in the sum
precisely when $j>0$. A positive label $i$ contributes as a tail
if its outgoing edge exists and $i<j$, and as a head if its incoming
edge has tail less than $j$. Writing $p(i)$ for the predecessor
when it exists, we get
\begin{equation}\label{eq:delta1}
\begin{aligned}
 \Delta_1K(i,j)
  ={}&\frac{\mathbf{1}\{j>0\}}{N}
      +\mathbf{1}\{0<i<j,\ \deg^+(i)=1\}\\
     &-\mathbf{1}\{p(i)\text{ exists and }p(i)<j\}.
\end{aligned}
\end{equation}
This also holds for $i=0$ since the source has no incoming edge.
The two indicators on the right differ by at most one in absolute
value, giving $|\Delta_1K(i,j)|\le1+1/N\le2$.
All the quantities on the right sides of
\eqref{eq:topdiff}, \eqref{eq:delta2} and \eqref{eq:delta1} are
determined by the neighbors of $i$ and $j$ and arithmetic on
$O(n)$ bits. Multiplying the differences by $N$ clears all
denominators.
\end{proof}

\subsection{From the table to a potential on the square}\label{sec:strip}

We now specify a single height at every vertex of a fine grid.
To see why two scales are useful, suppose that a square of side
$h$ is subdivided into $N$ equal intervals on each axis. A height
difference of $h$ times a table increment becomes $N$ times that
increment when we divide by the spacing $h/N$. We will multiply
each copy of $K$ by a difference of values of $\vV$. We choose $h$
so that even after multiplication by $N$ these terms remain small.

\paragraph{The two grid spacings.}
Throughout $[-1,2]^2$ take axis-aligned squares of side $h$ and
subdivide each into $N^2$ fine squares of side $s$, where
\begin{equation}\label{eq:grids}
        h=\frac{1}{64NL},\qquad s=\frac{h}{N},\qquad
        \delta=\frac{1}{64N}.
\end{equation}
The grid lines pass through integer multiples of the corresponding
spacing. Since $L=32(M+1)D$ and $M+1,N,D$ are powers of two,
$h=2^{-k}$ for an integer $k$ of polynomial size, and
$s=2^{-(k+n)}$. The addresses of all vertices therefore have
polynomial length. The arguments below hold more generally if $h$
is replaced by a smaller power of two and $s=h/N$, since we need
only $Lh\le\delta$.

\paragraph{One formula for all four sides.}
Fix a coarse square $Q$ with lower left vertex $\vp$, and let
$\ve_1,\ve_2$ be the two coordinate vectors. For each horizontal
edge take the first component of $\vV$ at its left endpoint, and
for each vertical edge take the second component at its lower
endpoint. In $Q$ this gives
\[
  \begin{array}{ll}
    A=V_1(\vp), & A'=V_1(\vp+h\ve_2),\\
    B=V_2(\vp), & B'=V_2(\vp+h\ve_1).
  \end{array}
\]
In particular, $|A'-A|,|B'-B|\le Lh\le\delta$.
For $0\le i,j\le N$ write $P_{ij}=P(\vp+s(i,j))$. With constant
coefficients the expression $h(AH(i)+BH(j))$ gives the desired
values on the bottom and left edges, but also gives coefficients
$A$ and $B$ on the top and right. Lemma~\ref{lem:table} allows
us to adjust these two sides independently. Set
\begin{equation}\label{eq:heights}
 \boxed{\displaystyle
   \frac{P_{ij}}{h}=AH(i)+BH(j)+(A'-A)K(i,j)+(B'-B)K(j,i).}
\end{equation}
For example, on the top side $H(N)=0$, $K(i,N)=H(i)$ and
$K(N,i)=0$, so $P_{iN}/h=AH(i)+(A'-A)H(i)=A'H(i)$.
The same substitutions on each side give
\begin{equation}\label{eq:traces}
 \begin{aligned}
 P_{i0}&=hAH(i), & P_{iN}&=hA'H(i),\\
 P_{0j}&=hBH(j), & P_{Nj}&=hB'H(j).
 \end{aligned}
\end{equation}
In particular all coarse vertices have height zero. The two
squares incident to a common edge read the same coefficient at
the same endpoint and order the $N+1$ fine vertices identically.
Thus they assign identical heights to the entire row or column.

Split every fine square along its descending diagonal and
interpolate the heights affinely on each of its two triangles.
The affine functions from any two adjacent triangles agree on
their common edge since they agree at both endpoints. We obtain
one continuous piecewise affine function
$P\colon[-1,2]^2\to\R$. The construction defines $P$ mathematically.
The reduction will compute differences of its heights without
constructing the table or evaluating these heights.

\begin{figure}[htbp]
\centering
\begin{tikzpicture}[font=\small,>=stealth]
 \begin{scope}[x=.505cm,y=.505cm]
   \node[above] at (4,9.3) {Boundary values of $P/h$};
   \fill[pathblue!5] (0,0) rectangle (8,8);
   \foreach \i in {1,...,7}{
      \draw[black!28] (0,\i)--(8,\i) (\i,0)--(\i,8);
   }
   \draw[thick,pathblue] (0,0)--(8,0) (0,0)--(0,8);
   \draw[thick,pathred] (0,8)--(8,8)--(8,0);
   \foreach \x/\y in {0/0,8/0,0/8,8/8}
      \fill (\x,\y) circle[radius=1.4pt];
   \node[below=2pt,pathblue] at (4,0) {$AH(i)$};
   \node[above=2pt,pathred] at (4,8) {$A'H(i)$};
   \node[left=2pt,pathblue] at (0,4) {$BH(j)$};
   \node[right=2pt,pathred] at (8,4) {$B'H(j)$};
   \filldraw[draw=Dartmouth,fill=Dartmouth!18,thick] (5,5) rectangle (6,6);
   \draw[Dartmouth] (5,6)--(6,5);
   \draw[->,Dartmouth,thick] (6,5.5)--(10.7,5.5);
   \node[above,Dartmouth,font=\footnotesize] at (9.55,5.5) {side $s$};
 \end{scope}
 \begin{scope}[shift={(8.4cm,0)},x=4.04cm,y=4.04cm]
   \node[above] at (.5,1.1625) {Gradients in a fine square};
   \fill[pathblue!8] (0,0)--(1,0)--(0,1)--cycle;
   \fill[pathred!8] (1,1)--(1,0)--(0,1)--cycle;
   \draw[black!65] (0,1)--(1,0);
   \draw[pathblue,very thick,->] (0,0)--(.97,0);
   \draw[pathblue,very thick,->] (0,0)--(0,.97);
   \draw[pathred,very thick,->] (0,1)--(.97,1);
   \draw[pathred,very thick,->] (1,0)--(1,.97);
   \node[pathblue] at (.29,.29) {$\vb^-$};
   \node[pathred] at (.71,.71) {$\vb^+$};
   \foreach \x/\y in {0/0,0/1,1/0,1/1}
      \fill (\x,\y) circle[radius=1.35pt];
   \node[below=2pt] at (0,0) {$P_{i,j}$};
   \node[below=2pt] at (1,0) {$P_{i+1,j}$};
   \node[above=2pt] at (0,1) {$P_{i,j+1}$};
   \node[above=2pt] at (1,1) {$P_{i+1,j+1}$};
 \end{scope}
\end{tikzpicture}
\caption{Left, the two copies of $K$ in~\eqref{eq:heights} change the top
and right sides independently. Right, a fine square with general
labels $i,j$. Each arrow indicates a height difference divided by
$s$ to compute one component of the gradient in the adjacent triangle.}
\label{fig:squares}
\end{figure}
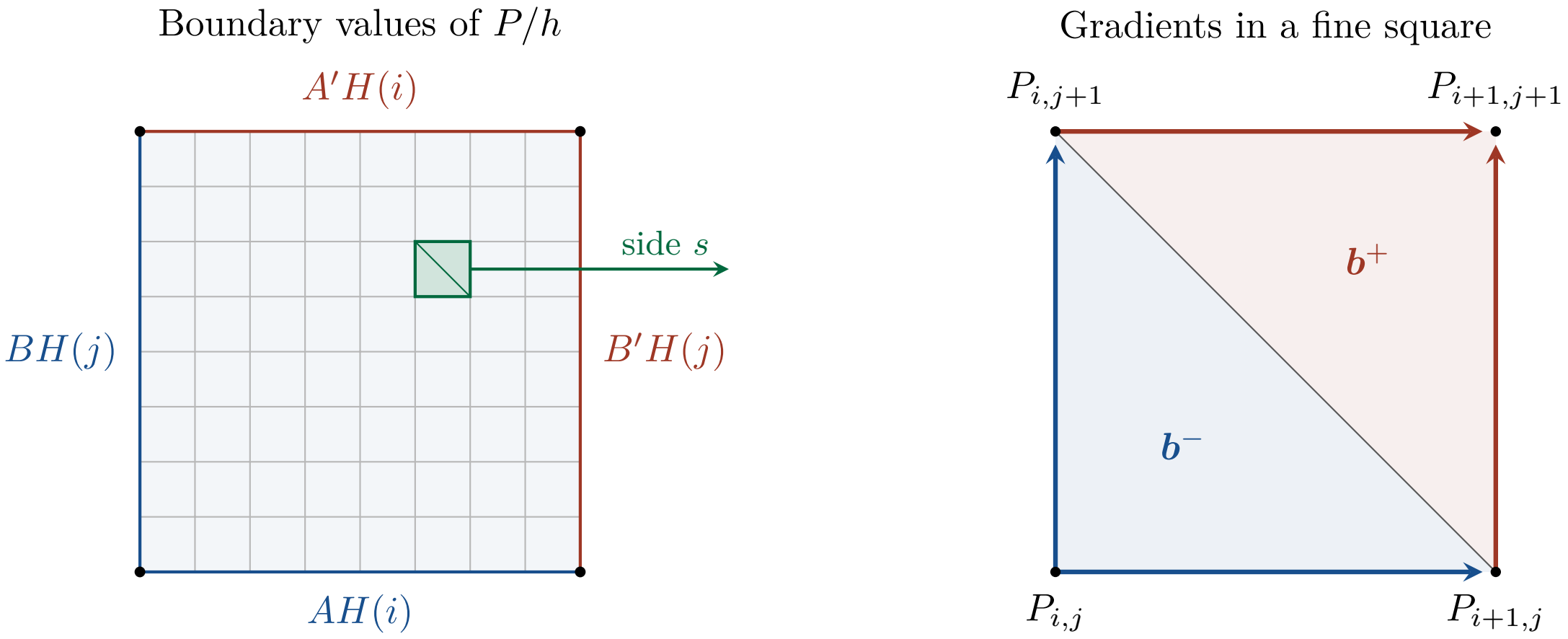

\paragraph{The slopes inside a fine square.}
For $0\le i,j<N$ the fine square with lower left vertex
$\vp+s(i,j)$ has \emph{column label} $i$ and \emph{row label} $j$.
Thus labels are local to the coarse square and repeat from $0$ to
$N-1$ in each coordinate. Let $\vb^-$ and $\vb^+$ be the gradients
of the affine functions on the triangles below and above the
diagonal, respectively. We refer to these constant vectors as
the slopes of the triangles. They are defined from the affine
functions even at triangles incident to a grid line where $P$
may fail to be differentiable.

\begin{lemmabox}
\begin{lemma}\label{lem:direction}
Let $\vb$ be the slope of either triangle in fine square $(i,j)$
of $Q$. It can be computed exactly from its address and the input
circuits in polynomial time. For every $\vu\in[-1,2]^2$ at
sup-norm distance at most $h$ from $Q$,
\[
 \begin{aligned}
  i\text{ is not an answer}&\ \Longrightarrow\
             |b_1-V_1(\vu)|\le 1/16,\\
  j\text{ is not an answer}&\ \Longrightarrow\
             |b_2-V_2(\vu)|\le 1/16 .
 \end{aligned}
\]
Each component is an integer multiple of $h$ of polynomial encoding
length, including when a label is an answer.
\end{lemma}
\end{lemmabox}

\begin{proof}
The slope of an affine function in either coordinate equals its
change along the corresponding coordinate edge divided by $s$.
The lower triangle has the bottom and left edges of the fine square.
The upper triangle has the top and right edges
(Figure~\ref{fig:squares}). Consequently
\[
 \vb^-=\frac1s
 \begin{pmatrix}P_{i+1,j}-P_{ij}\\ P_{i,j+1}-P_{ij}\end{pmatrix},
 \qquad
 \vb^+=\frac1s
 \begin{pmatrix}P_{i+1,j+1}-P_{i,j+1}\\ P_{i+1,j+1}-P_{i+1,j}\end{pmatrix}.
\]
Write $(r,t)=(i,j)$ for the lower triangle and
$(r,t)=(i+1,j+1)$ for the upper triangle.
Subtracting the heights in~\eqref{eq:heights} along the horizontal
edge cancels $BH(t)$ and gives
\[
 P_{i+1,t}-P_{i,t}
 =h\bigl(A\Delta H(i)+(A'-A)\Delta_1K(i,t)
                         +(B'-B)\Delta_2K(t,i)\bigr).
\]
In the transposed term it is the second index that changes.
For the vertical edge the first term $AH(r)$ cancels instead.
Since $h/s=N$, the two partial derivatives are
\begin{equation}\label{eq:slopes}
\begin{aligned}
 b_1&=N\bigl(A\Delta H(i)+(A'-A)\Delta_1K(i,t)
                              +(B'-B)\Delta_2K(t,i)\bigr),\\
 b_2&=N\bigl(B\Delta H(j)+(A'-A)\Delta_2K(r,j)
                              +(B'-B)\Delta_1K(j,r)\bigr).
\end{aligned}
\end{equation}

Suppose $i$ is not an answer. Equation~\eqref{eq:topdiff} gives
$N\Delta H(i)=1$, so by Lemma~\ref{lem:table},
\[
 |b_1-A|
 \le N\bigl(|A'-A|\,|\Delta_1K(i,t)|
          + |B'-B|\,|\Delta_2K(t,i)|\bigr)
 \le 3N\delta .
\]
The sup-norm diameter of $Q$ is $h$, so
$\norm{\vu-\vp}\le2h$. In particular
$|A-V_1(\vu)|\le2Lh\le2\delta$. Combining the bounds gives
\begin{equation}\label{eq:localerror}
 |b_1-V_1(\vu)|\le3N\delta+2\delta
   =\frac{3}{64}+\frac{1}{32N}\le\frac1{16},
\end{equation}
where $N\ge2$. If $j$ is not an answer then $N\Delta H(j)=1$,
and the second line of~\eqref{eq:slopes} gives
$|b_2-B|\le N(\delta+2\delta)$. Since $|B-V_2(\vu)|\le2\delta$,
the same bound follows for $b_2$. The horizontal estimate is
independent of the row label, and the vertical estimate is
independent of the column label.

\paragraph{Computing and encoding the slopes.}
At a coarse vertex the coordinates of $\vz$ in~\eqref{eq:target}
are multiples of $h$ because $D$ is an integer and $1/2$ is a
multiple of $h$. Clipping preserves this property. The interpolation
weights of $W$ are obtained by multiplying the clipped coordinates
by the integer $M$, subtracting integers and taking affine
combinations with integer coefficients. Hence $A,A',B,B'$ are
all multiples of $h$. Lemma~\ref{lem:table} makes every coefficient
of these samples in~\eqref{eq:slopes} an integer. In particular,
both $b_\ell/h$ are integers.

For an explicit size bound, $\norm{W(\vx)}\le1$ on the unit square and
$\norm{\vz-\Pi\vz}\le2D$ on $[-1,2]^2$. Thus each sample has
magnitude at most $U=4(1+2D)$. Using $|N\Delta H|\le N+1$ in
\eqref{eq:slopes} yields
\begin{equation}\label{eq:slope-size}
       |b_\ell/h|\le \bigl((N+1)U+3N\delta\bigr)/h .
\end{equation}
The binary length of this bound is $O(n+k+\log D)$. From a global
fine-square address, division with remainder by $N$ in each
coordinate gives the coarse-square address and the labels $i,j$.
We evaluate $\vV$ at three coarse vertices as in
Section~\ref{sec:target} and compute the differences in
\eqref{eq:slopes} by Lemma~\ref{lem:table}. All intermediate
quantities have polynomial bit length. This proves the claimed
running time for both triangles.
\end{proof}

\subsection{Averaging along a diagonal}\label{sec:average}

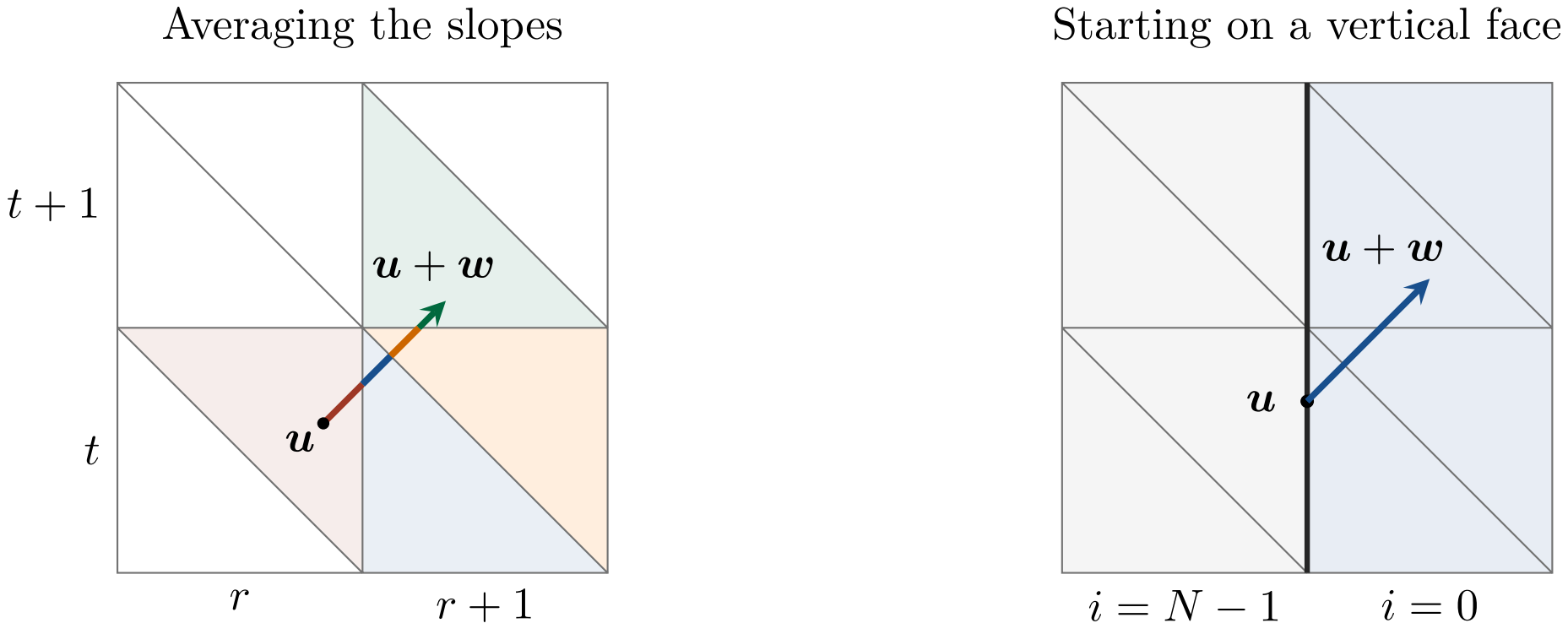
\begin{figure}[tbp]
\centering
\begin{tikzpicture}[font=\small,>=stealth]
 \begin{scope}[x=1.92cm,y=1.92cm]
  \node[above=4pt] at (1,2) {Averaging the slopes};
  \fill[pathred!9] (0,1)--(1,1)--(1,0)--cycle;
  \fill[pathblue!9] (1,0)--(2,0)--(1,1)--cycle;
  \fill[orange!13] (2,1)--(2,0)--(1,1)--cycle;
  \fill[Dartmouth!10] (1,1)--(2,1)--(1,2)--cycle;
  \draw[black!55] (0,0) rectangle (2,2) (1,0)--(1,2) (0,1)--(2,1)
      (0,1)--(1,0) (0,2)--(2,0) (1,2)--(2,1);
  \draw[pathred,line width=1.4pt] (.84,.61)--(1,.77);
  \draw[pathblue,line width=1.5pt] (1,.77)--(1.115,.885);
  \draw[orange!80!black,line width=1.5pt] (1.115,.885)--(1.23,1);
  \draw[Dartmouth,->,line width=1.4pt] (1.23,1)--(1.34,1.11);
  \fill (.84,.61) circle[radius=1.35pt] node[below left,inner sep=1.6pt] {$\vu$};
  \node[above=3pt,inner sep=1.2pt] at (1.29,1.11) {$\vu+\vw$};
  \node[below] at (.5,0) {$r$};
  \node[below] at (1.5,0) {$r+1$};
  \node[left] at (0,.5) {$t$};
  \node[left] at (0,1.5) {$t+1$};
 \end{scope}
 \begin{scope}[shift={(7.4cm,0)},x=1.92cm,y=1.92cm]
  \node[above=4pt] at (1,2) {Starting on a vertical face};
  \fill[black!4] (0,0) rectangle (1,2);
  \fill[pathblue!10] (1,0) rectangle (2,2);
  \draw[black!55] (0,0) rectangle (2,2) (0,1)--(2,1)
      (0,1)--(1,0) (0,2)--(2,0) (1,2)--(2,1);
  \draw[black!85,line width=1.2pt] (1,0)--(1,2);
  \fill (1,.70) circle[radius=1.5pt];
  \node[left=3pt] at (1,.70) {$\vu$};
  \draw[->,pathblue,line width=1.4pt] (1,.70)--(1.5,1.20);
  \node[inner sep=1pt] at (1.31,1.32) {$\vu+\vw$};
  \node[below] at (.5,0) {$i=N-1$};
  \node[below] at (1.5,0) {$i=0$};
 \end{scope}
\end{tikzpicture}
\caption{Left, the segment visits four triangles in three squares.
It crosses a vertical edge, a diagonal and a horizontal edge in
that order. Each slope
is weighted by the fraction of the segment in its triangle.
Right, at either vertical face the segment immediately enters a
column with label zero. At the right face this column belongs to the
extension beyond the unit square.}
\label{fig:average}
\end{figure}

The slopes of $P$ may jump at triangle boundaries. To obtain a
$C^1$ objective, translate a short segment with its starting point
and average the values of $P$ along it (Figure~\ref{fig:average}).
Set
\begin{equation}\label{eq:average}
    \vw=(s/2,s/2),\qquad
    f_{\mat J}(\vu)=\int_0^1 P(\vu+\theta\vw)\,d\theta ,
    \qquad \vu\in[0,1]^2.
\end{equation}
The subscript records which $\mat J$ was used to define $\vV$ in
\eqref{eq:target}. The segment stays in $[-1,2]^2$ even for starting
points in a neighborhood of the unit square.

\begin{lemmabox}
\begin{lemma}\label{lem:average}
The function $f_{\mat J}$ is continuously differentiable and
piecewise quadratic. Its gradient is the continuous piecewise
affine map
\begin{equation}\label{eq:averaged-gradient}
    \vG_{\mat J}(\vu)=\int_0^1\grad P(\vu+\theta\vw)\,d\theta .
\end{equation}
For each $\vu$ at most four fine squares contribute to this integral
for a set of parameters of positive length.
\end{lemma}
\end{lemmabox}

\begin{proof}
Every triangle edge is horizontal, vertical or parallel to $(1,-1)$.
A line in direction $\vw$ meets each such edge at most once.
For a fixed $\vu$, all but finitely many $\theta\in[0,1]$ therefore
give points strictly inside triangles. Values of the integrand at
the remaining parameters have no effect on~\eqref{eq:averaged-gradient}.

The continuous function $P$ is Lipschitz. Indeed, take the maximum
of the $\ell_1$ norms of the finitely many triangle slopes and split
any line segment into portions contained in closed triangles. The
maximum bounds the change in $P$ per unit of sup-norm length.
For each coordinate $\ell$ and each sufficiently small $d\ne0$, the
difference quotient for $f_{\mat J}$ is
\[
  \frac{f_{\mat J}(\vu+d\ve_\ell)-f_{\mat J}(\vu)}{d}
  =\int_0^1
    \frac{P(\vu+\theta\vw+d\ve_\ell)-P(\vu+\theta\vw)}{d}\,d\theta .
\]
The integrand is bounded in absolute value by the Lipschitz constant
just obtained. At every parameter giving an interior point of a
triangle it converges to the corresponding partial derivative of $P$.
Dominated convergence proves~\eqref{eq:averaged-gradient}.
If $\vu_k\to\vu$, for each such parameter the points
$\vu_k+\theta\vw$ eventually lie in the same triangle as
$\vu+\theta\vw$. Their slopes then agree. Dominated convergence
applied again shows $\vG_{\mat J}(\vu_k)\to\vG_{\mat J}(\vu)$,
proving continuous differentiability. The argument works also at
boundary points by the extension in~\eqref{eq:average}.

\paragraph{Time spent in each triangle.}
Scale coordinates by $1/s$ and write $\vU=\vu/s$.
A fine square with global address $(r,t)$ has lower left corner
$s(r,t)$ before scaling. Relative to this corner the segment has
coordinates
\[
                 (x+\theta/2,y+\theta/2),
       \qquad x=U_1-r,\quad y=U_2-t .
\]
For the point to lie in the square, each coordinate must lie in
$[0,1]$. Intersecting the two resulting intervals with $[0,1]$ gives
a lower bound $\ell$ and an upper bound $b$ on $\theta$,
\[
       \ell=\max\{0,-2x,-2y\},\qquad
       b=\min\{1,2-2x,2-2y\}.
\]
The descending diagonal is reached when $x+y+\theta=1$.
Let $d=1-x-y$ and write $[z]_+=\max\{0,z\}$. The lengths of
the parameter intervals in the two triangles are therefore
\begin{equation}\label{eq:lengths}
   \lambda^-_{rt}=[\min\{b,d\}-\ell]_+,\qquad
   \lambda^+_{rt}=[b-\max\{\ell,d\}]_+ .
\end{equation}
These formulas also give zero for an empty interval or a single
point. They apply without change when the segment passes through
a vertex. Both lengths are in $[0,1]$.

With $\vb^-_{rt},\vb^+_{rt}$ the two slopes from
Lemma~\ref{lem:direction}, it follows that
\begin{equation}\label{eq:sum}
  \vG_{\mat J}(\vu)=\sum_{r,t}
       \bigl(\lambda^-_{rt}\vb^-_{rt}+\lambda^+_{rt}\vb^+_{rt}\bigr),
\end{equation}
where the sum ranges over the fine squares of $[-1,2]^2$.
Each coordinate of the segment increases by just $s/2$, so it
visits at most two columns and at most two rows for positive
time. This proves the claimed bound on the number of squares.

For each fixed address the two lengths are continuous piecewise
affine functions of $\vu$ by~\eqref{eq:lengths}. The sum is finite,
so $\vG_{\mat J}$ is piecewise affine. To see the corresponding
statement for the objective, fix a convex cell on which
$\vG_{\mat J}$ is affine and a point $\vp$ in that cell.
For any $\vu$ in the cell, integration along the segment from
$\vp$ to $\vu$ gives
\[
 f_{\mat J}(\vu)-f_{\mat J}(\vp)
 =\tfrac12\bigl(\vG_{\mat J}(\vp)+\vG_{\mat J}(\vu)\bigr)^\top
          (\vu-\vp).
\]
The right side is quadratic in $\vu$. The finitely many such
cells and their boundaries cover the domain.
\end{proof}

In particular, $\vG_{\mat J}$ is conservative even though the
target $\vV$ need not be. For any piecewise $C^1$ path $\gamma$
from $\vu$ to $\vv$, the chain rule gives
\[
  \int_\gamma \vG_{\mat J}\cdot d\vx=f_{\mat J}(\vv)-f_{\mat J}(\vu).
\]
The remaining task is to implement~\eqref{eq:sum} without evaluating
either endpoint value.

\subsection{An exact linear circuit for the gradient}\label{sec:smooth}

The sum in~\eqref{eq:sum} has exponentially many terms. Although
only four squares can contribute at any point, selecting a square
by rounding its coordinates would introduce a discontinuity. We
group the squares according to the parities of their two indices,
following the interpolation method of \citet{kppy}. Within each
group, a change of address occurs in a region where the entire
group contributes zero.

\begin{lemmabox}
\begin{lemma}\label{lem:circuit}
From the \EOL{} instance and the parameters of the construction,
one can construct in polynomial time a linear arithmetic circuit
that computes $\vG_{\mat J}(\vu)$ exactly at every $\vu\in[0,1]^2$.
\end{lemma}
\end{lemmabox}

\begin{proof}
Put $R=1/s=2^{k+n}$. For an integer address $(r,t)$ with
$-R\le r,t<2R$, Lemma~\ref{lem:direction} computes the four signed
integers $b^\pm_{rt,\ell}/h$, $\ell=1,2$. Assign zero to all four
outputs at other addresses. This computation has a polynomial-size
Boolean circuit constructible in polynomial time. Indeed, the
arithmetic in~\eqref{eq:slopes} is on integers after the indicated
scaling. Division with remainder by $N$ separates the low $n$ bits
from the coarse address. To locate a color square one multiplies
a clipped coordinate in units of $h$ by $M$ and divides by $2^k$,
keeping the remainder for interpolation. Comparisons, additions and
multiplications of these polynomial-length integers have polynomial-size
Boolean circuits, and we insert copies of the input and color circuits
for the required evaluations. A common signed output width for all
addresses follows from~\eqref{eq:slope-size}.

\paragraph{One possible address for each pair of parities.}
Fix a column parity $c\in\{0,1\}$. In the scaled coordinates of
Section~\ref{sec:average}, positive time in column $r$ requires
\[
                        r-\tfrac12<U_1<r+1.
\]
Indeed, the segment starts at $U_1$ and ends at $U_1+1/2$ in
this coordinate. Two columns of the same parity are at least
two units apart, so at most one satisfies the inequalities.
Define
\begin{equation}\label{eq:address}
        T_c(\xi)=1+\frac{\xi+3/4-c}{2},\qquad
        r_c(\xi)=2\bigl(\lfloor T_c(\xi)\rfloor-1\bigr)+c .
\end{equation}
If the segment spends positive time in column $r=2q+c$, then
\[
         T_c(U_1)=q+1+\frac{U_1-r+3/4}{2},
         \qquad \frac18<\frac{U_1-r+3/4}{2}<\frac78 .
\]
Thus $r_c(U_1)=r$ and $T_c(U_1)$ is more than $1/8$ from every
integer. Figure~\ref{fig:parity} illustrates why the address may
change without affecting the sum. The same argument for row parity
$c'$ gives the
candidate $r_{c'}(U_2)$. In particular, if a square of parity
$(c,c')$ contributes, both of these distances from integers exceed
$1/8$.

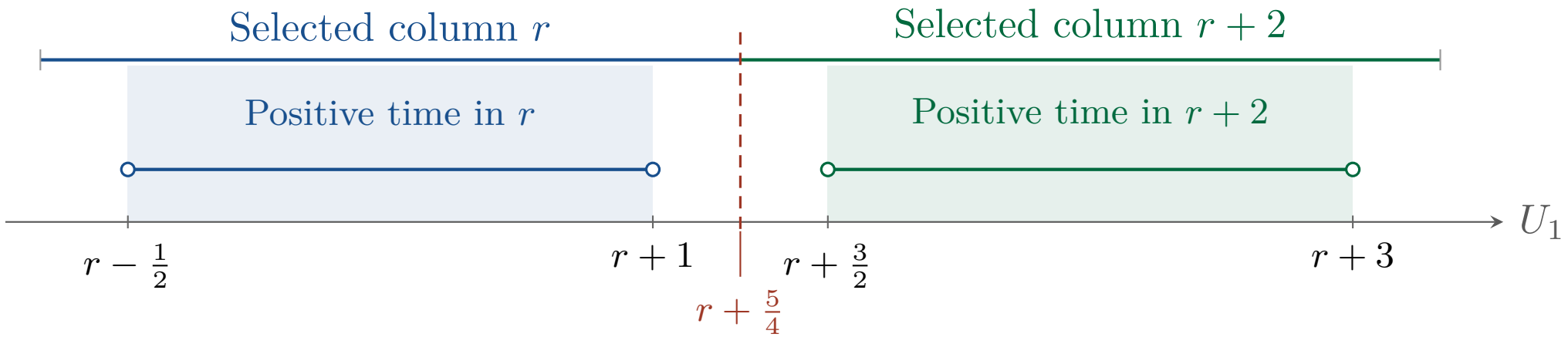
\begin{figure}[htbp]
\centering
\begin{tikzpicture}[x=3.0cm,y=1cm,font=\small,>=stealth]
 \fill[pathblue!9] (-.5,0) rectangle (1,1.34);
 \fill[Dartmouth!10] (1.5,0) rectangle (3,1.34);
 \draw[black!65,->] (-.85,0)--(3.43,0) node[right] {$U_1$};
 \draw[pathblue,thick] (-.75,1.39)--(1.25,1.39);
 \draw[Dartmouth,thick] (1.25,1.39)--(3.25,1.39);
 \foreach \x in {-.75,3.25}
    \draw[black!40] (\x,1.30)--(\x,1.48);
 \node[above,pathblue] at (.25,1.42) {Selected column $r$};
 \node[above,Dartmouth] at (2.25,1.42) {Selected column $r+2$};
 \draw[pathred,densely dashed,semithick] (1.25,-.06)--(1.25,1.65);
 \node[font=\footnotesize,pathblue] at (.25,.94) {Positive time in $r$};
 \node[font=\footnotesize,Dartmouth] at (2.25,.94) {Positive time in $r+2$};
 \draw[thick,pathblue] (-.5,.45)--(1,.45);
 \draw[thick,Dartmouth] (1.5,.45)--(3,.45);
 \foreach \x/\col in {-.5/pathblue,1/pathblue,1.5/Dartmouth,3/Dartmouth}
   \filldraw[draw=\col,fill=white,semithick] (\x,.45) circle[radius=1.6pt];
 \foreach \x/\lab in {-.5/{r-\frac12},1/{r+1},1.5/{r+\frac32},3/{r+3}}{
   \draw[black!60] (\x,.055)--(\x,-.055);
   \node[below=1.5pt,font=\footnotesize] at (\x,0) {$\lab$};
 }
 \node[pathred,below,font=\footnotesize] at (1.25,-.45) {$r+\frac54$};
 \draw[thin,pathred] (1.25,-.08)--(1.25,-.47);
\end{tikzpicture}
\caption{Two consecutive columns of the same parity. The selected
index changes at $U_1=r+5/4$, a distance $1/4$ from each interval
of positive time. Throughout the gap, columns of this parity
contribute zero.}
\label{fig:parity}
\end{figure}

\paragraph{Reading the address with continuous gates.}
We explain how to obtain the digits of $\lfloor T\rfloor$ when
they are needed, for $T=T_c(U_1)$ or $T=T_{c'}(U_2)$. Let
$p=k+n+2$, so $0\le T<2^p$ since $0\le U_\ell\le R$.
Set $x_0=T/2^p$ and $\eta=2^{-p}/16$. For $j=1,\ldots,p$ compute
\begin{equation}\label{eq:bits}
 \begin{aligned}
 \beta_j&=\clip\left(\frac{x_{j-1}-1/2+\eta}{2\eta}\right),&
 g_j&=\clip\left(\frac{|x_{j-1}-1/2|-\eta}{\eta}\right),&
 x_j&=2x_{j-1}-\beta_j .
 \end{aligned}
\end{equation}
Here $|z|=\max\{z,-z\}$. All operations are linear arithmetic gates.
The update maps $[0,1]$ to itself. Outside the transition interval
$[1/2-\eta,1/2+\eta]$ it is either $2x$ or $2x-1$. Inside this
interval it is affine between $1-2\eta$ and $2\eta$.

Let $g$ be the minimum of all $2p$ values $g_j$ from the two
coordinates. Two facts relate these computations to the desired
address.
\begin{enumerate}
\item If $g>0$, then every comparison is at distance greater than
$\eta$ from $1/2$. Consequently each $\beta_j$ is the bit indicating
$x_{j-1}\ge1/2$. Iterating the update gives
\[
   T=\sum_{j=1}^p 2^{p-j}\beta_j+x_p,\qquad 0\le x_p<1.
\]
The strict upper bound follows by induction from $x_0<1$ and the
exact binary update. The sum therefore gives $\lfloor T\rfloor$.
\item If the parity pair contributes, then $g=1$. To prove this,
assume inductively that all earlier bits of one coordinate are
exact. Before comparison $j$ the update gives
\[
 x_{j-1}-\tfrac12
 =\frac{T-\bigl(\sum_{i<j}2^{p-i}\beta_i+2^{p-j}\bigr)}
             {2^{p-j+1}} .
\]
The expression in parentheses is an integer. The distance bound
following~\eqref{eq:address} shows that the absolute value of this
quotient exceeds $2^{-p}/8=2\eta$. Thus $g_j=1$ and the next bit
is exact. This starts with an empty sum and holds for both coordinates.
\end{enumerate}

\paragraph{Computing the weighted slopes.}
Form the two address coordinates by~\eqref{eq:address}, replacing
each floor by the corresponding weighted sum of the $\beta_j$.
For the Boolean computation of the slopes, feed the two strings
of digits to a circuit that first performs the integer operations
in~\eqref{eq:address}. Replace its AND, OR and NOT gates by
$\min$, $\max$ and $x\mapsto1-x$, respectively. These gates agree
with the Boolean operations on bits and always map inputs in
$[0,1]$ to outputs in $[0,1]$.

Compute the two lengths in~\eqref{eq:lengths} with the address
coordinates just formed, and replace each length $\lambda$ by
$\rho=\min\{\lambda,g\}$. If $g=0$, both resulting weights vanish.
If $0<g<1$, the address is exact but no square of this parity
contributes, so both lengths vanish. When $g=1$ the address is
exact and the lengths are unchanged. These cases include every
point at which a digit changes.

It remains to multiply a slope by $\rho$ using linear gates.
If the signed integer for a component has bits $e_0,\ldots,e_{b-1}$
in two's complement, the required expression is
\[
        h\left(\sum_{i=0}^{b-2}2^i\min\{e_i,\rho\}
                 -2^{b-1}\min\{e_{b-1},\rho\}\right).
\]
For a bit $e$, $\min\{e,\rho\}=e\rho$ because $0\le\rho\le1$.
If a digit is unreliable, $\rho=0$ and all minima vanish even
for fractional $e_i$. This computes exactly the contribution of
one triangle. Summing the two triangles for each of the four parity
pairs gives~\eqref{eq:sum}. The construction uses polynomially many
gates and every scalar has polynomial encoding length.
\end{proof}

\paragraph{Bounds for linear arithmetic circuits.}
We record two general bounds used below. Consider a circuit with
$S$ gates and rational constants of bit length at most $B\ge1$.
Start with Lipschitz bound one for input coordinates and zero for
constants. At sums and differences add the two bounds, at minima
and maxima take their maximum, and at multiplication by a scalar
$c$ multiply by $|c|$. Each rule follows from the triangle
inequality or the fact that $\min$ and $\max$ are $1$-Lipschitz
in the sup norm on pairs. Each gate increases the largest bound
so far by a factor at most $2^B$. Hence $2^{BS}$ is a valid
sup-norm Lipschitz bound with polynomial encoding length.

If one fixes one input at each minimum and maximum, every gate
becomes affine. Each coefficient, including the constant term,
has magnitude at most $2^{B(S+1)}$ by the same induction starting
at $2^B$. A common denominator divides the product of the
denominators of all constant and scaling gates, counting each
gate once. Indeed, sums preserve the common denominator for the
preceding gates, and each new scalar introduces at most its own
denominator. Hence every affine coefficient has polynomial bit
length. This also applies to the inequalities specifying when
the chosen inputs attain their minima or maxima.

\subsection{Decoding every approximate fixed point}\label{sec:decoder}

The averaging step might appear to allow large slopes of opposite
signs to cancel. We show that whenever the labels encountered by
the segment give no answer, all its slopes are close to a single
vector. At the boundary we need this fact only in the coordinate
normal to the face.

\begin{lemmabox}
\begin{lemma}\label{lem:decode}
For either choice of $\mat J$ in~\eqref{eq:target}, the field
$\mat J\vG_{\mat J}$ points strictly outward on the unit square.
Given the original instance and any rational $\vu\in[0,1]^2$ with
$\gap_{\mat J\vG_{\mat J}}(\vu)\le\eps$, one can recover an answer
in time polynomial in the instance size and the encoding length
of $\vu$ and $\eps$.
\end{lemma}
\end{lemmabox}

\begin{proof}
For every $\theta\in[0,1]$, the point $\vu+\theta\vw$ is within
$s/2\le h$ of $\vu$. Thus for any coarse square visited by the
segment we may apply Lemma~\ref{lem:direction} with the \emph{same}
reference point $\vu$.

\paragraph{Boundary signs.}
If $u_\ell=0$ or $u_\ell=1$, the segment starts on a coarse grid
line in coordinate $\ell$. For $0<\theta\le1$ it moves a distance
in $(0,s/2]$ in the positive direction, so the corresponding local
label is $0$ (Figure~\ref{fig:average}). This holds also on the
upper and right faces because $P$ is defined beyond the unit square.
The known source $0$ is excluded from the answers. Regardless of
the other label, Lemma~\ref{lem:direction} therefore gives
\[
   |(\vG_{\mat J}(\vu))_\ell-V_\ell(\vu)|
   \le \int_0^1
       |\partial_\ell P(\vu+\theta\vw)-V_\ell(\vu)|\,d\theta
   \le 1/16 .
\]
As in Lemma~\ref{lem:average}, we disregard the finitely many
crossings. By Lemma~\ref{lem:target}, $(\mat J\vV(\vu))_\ell$
is at most $-4Da=-2(D-1)$ on the lower face and at least
$4Da=2(D-1)$ on the upper face. Multiplication by $\mat J$
preserves the coordinate error, and $D\ge2$, proving strict
outward signs.

\paragraph{Recovering an answer.}
Compute $\Pi\vz$ by~\eqref{eq:target} and choose a color square
containing it, using the boundary convention in
Section~\ref{sec:target}. Query all four colors. If the square is
trichromatic, return the answer supplied by the planar reduction.

Otherwise inspect the fine squares visited for positive time.
In each coordinate the only possible indices are
$\lfloor U_\ell\rfloor$ and $\lfloor U_\ell\rfloor+1$.
For each of the four pairs, test whether
$\lambda^-_{rt}+\lambda^+_{rt}>0$ by~\eqref{eq:lengths}. For
each successful test, take $i=r\bmod N$ and $j=t\bmod N$ and
check both labels with the predecessor and successor circuits.
Return any answer found. All tests are exact rational computations
on numbers of polynomial bit length.

Suppose that neither step returns an answer. For almost every
$\theta$, neither label of the visited square is an answer.
Both estimates of Lemma~\ref{lem:direction} apply, so
\[
   \norm{\vG_{\mat J}(\vu)-\vV(\vu)}
   \le\int_0^1\norm{\grad P(\vu+\theta\vw)-\vV(\vu)}\,d\theta
   \le 1/16 .
\]
The color square was missing a color. By Lemma~\ref{lem:target}
some coordinate $\ell$ has $|(\mat J\vV(\vu))_\ell|\ge4/3$.
In this coordinate $\mat J\vG_{\mat J}(\vu)$ has the same sign
and magnitude at least $4/3-1/16>1$.
If the sign is positive, Lemma~\ref{lem:target} implies $u_\ell>a$.
The projected update sets this coordinate to zero, moving it by
$u_\ell>a$. If the sign is negative, then $u_\ell<1-a$, and
the update sets the coordinate to one, moving it by $1-u_\ell>a$.
In either case $\gap_{\mat J\vG_{\mat J}}(\vu)>a>\eps$, a
contradiction.
\end{proof}

\begin{proof}[Proof of Theorem~\ref{thm:main}]
Take $\mat J=\mat{Id}_2$. By Lemmas~\ref{lem:average}
and~\ref{lem:circuit} the reduction produces a polynomial-size
linear arithmetic circuit computing the gradient of a $C^1$
piecewise quadratic function. Lemma~\ref{lem:decode} gives the
outward signs and a polynomial-time reduction from \EOL{} for
every fixed $0\le\eps<1/2$, including $\eps=0$. Membership was
proved in Section~\ref{sec:membership}. Finally the projection
always lies in $[0,1]^2$, so its sup-norm distance from
$(1/2,1/2)$ is at most $1/2$ when the update starts there.
\end{proof}

\section{Consequences of the conservative embedding}\label{sec:applications}

The proof of Theorem~\ref{thm:main} gives more than a reduction for
the projected step. The strict boundary signs let us remove the
projection, and the freedom to choose $\mat{J}$ lets us treat descent and
ascent in the same construction.

\subsection{Pure gradient descent and global convergence}\label{sec:pure}

\begin{proof}[Proof of Theorem~\ref{thm:pure}]
Take $\eps=1/64$ in Theorem~\ref{thm:main}, so $D=2$. Write
$p=f_{\mat{Id}_2}$ and $\vG=\grad p$. By Section~\ref{sec:smooth}
we can compute a power of two $L_G\ge\Lip_\infty(\vG)$ of polynomial
bit length. If the original gradient circuit has encoding length
$r$, take $L_G\ge2^r$ as well and put
\[
        \alpha=\frac1{4L_G},\qquad
        \widehat f(\vu)=\alpha(p(\vu)-p(\vzero)),\qquad
        \widehat{\vG}=\alpha \vG.
\]
Only the last expression has to be implemented. A minimizer of $p$
exists by compactness. It is an interior point by the KKT conditions
and Lemma~\ref{lem:decode}, so $\vG$ vanishes there. The square has
sup-norm diameter one, giving $\norm{\vG(\vu)}\le L_G$ everywhere.
Integrating on the segment from $\vzero$ to $\vu$ gives
$|p(\vu)-p(\vzero)|\le L_G\|\vu\|_1\le 2L_G$. Consequently
\[
 |\widehat f|\le 1/2,\qquad
 \|\widehat{\vG}\|_2\le\sqrt2/4,\qquad
 \Lip_2(\widehat{\vG})\le\sqrt2\Lip_\infty(\widehat{\vG})
 \le\sqrt2/4.
\]

For each $i$, let $\vu^{(0)}$ and $\vu^{(1)}$ be obtained by
setting $u_i$ to zero and one, respectively. Using the boundary
signs and $\Lip_\infty(\widehat{\vG})\le1$ gives
\[
  \widehat G_i(\vu)\le\widehat G_i(\vu^{(0)})+u_i<u_i,\qquad
  \widehat G_i(\vu)\ge\widehat G_i(\vu^{(1)})-(1-u_i)>u_i-1 .
\]
Thus
\begin{equation}\label{eq:inside}
                 u_i-1<\widehat G_i(\vu)<u_i ,
\end{equation}
and the pure step $\vT(\vu)=\vu-\widehat{\vG}(\vu)$ takes the
square into its interior. If $\norm{\vu-\vT(\vu)}\le\alpha/64$,
then $\gap_{\vG}(\vu)\le\norm{\vG(\vu)}\le1/64$ and
Lemma~\ref{lem:decode} applies. The accuracy $\alpha/64$ equals $2^{-b}$ for
$b=8+\log_2 L_G\ge r+8$. Its binary encoding has polynomial length. This proves
hardness for both the approximate and the exact problem. Membership
follows by finding an exact fixed point of the linear circuit for
$\vT$ as in Section~\ref{sec:membership}.

It remains to show that every orbit converges. Let $\vu_{k+1}=\vT(\vu_k)$
and put $\vg_k=\widehat{\vG}(\vu_k)$. Since $\Lip_2(\widehat{\vG})\le1$,
\begin{align*}
 \widehat f(\vu_k)-\widehat f(\vu_{k+1})
 &=\int_0^1\widehat{\vG}(\vu_k-t\vg_k)^\top\vg_k\,dt\\
 &\ge\int_0^1\bigl(\|\vg_k\|_2^2
  -\|\widehat{\vG}(\vu_k-t\vg_k)-\vg_k\|_2\|\vg_k\|_2\bigr)\,dt\\
 &\ge\int_0^1(1-t)\|\vg_k\|_2^2\,dt .
\end{align*}
We obtain the descent inequality
\begin{equation}\label{eq:descent}
 \widehat f(\vu_k)-\widehat f(\vu_{k+1})\ge
             \tfrac12\|\widehat{\vG}(\vu_k)\|_2^2.
\end{equation}
The values decrease to a finite limit $a$ because $\widehat f$ is
bounded below. Summing~\eqref{eq:descent} gives
$\sum_k\|\vg_k\|_2^2\le 2(\widehat f(\vu_0)-a)$ and hence
$\vg_k\to\vzero$. To deduce convergence of the points we show
that the step lengths themselves are summable.

Take a finite polyhedral subdivision on which $\widehat f$ is quadratic,
and consider the closures of its full-dimensional cells. These closed
cells cover $[0,1]^2$. In every cell visited infinitely often,
compactness gives a limit point $\vu_*$ of the orbit in that cell with
$\widehat f(\vu_*)=a$ and $\widehat{\vG}(\vu_*)=\vzero$. Writing $\mat{A}$ for the symmetric
Hessian of the quadratic on this cell, we have throughout the cell
\[
  \widehat f(\vu)-a=\tfrac12(\vu-\vu_*)^\top \mat{A}(\vu-\vu_*),\qquad
  \widehat{\vG}(\vu)=\mat{A}(\vu-\vu_*).
\]
These identities hold up to the boundary by continuity. If $\mat{A}\ne\mat{0}$, let
$\mu_*$ be the smallest absolute value of a nonzero eigenvalue. Writing $v_i$
for the coordinates of $\vu-\vu_*$ in an orthonormal eigenbasis of $\mat{A}$, we obtain
\[
 |\widehat f(\vu)-a|
 \le\tfrac12\sum_i|\mu_i|v_i^2
 \le\frac{1}{2\mu_*}\sum_i\mu_i^2v_i^2
 =\frac{1}{2\mu_*}\|\widehat{\vG}(\vu)\|_2^2 .
\]
For $\mat{A}=\mat{0}$ the left side is zero. There are finitely many cells and
eventually the orbit visits only cells it visits infinitely often.
Thus for some $C\ge1$ and all sufficiently large $k$,
$e_k=\widehat f(\vu_k)-a\le C\|\widehat{\vG}(\vu_k)\|_2^2$.
By~\eqref{eq:descent},
\[
    e_{k+1}\le(1-1/(2C))e_k,\qquad
    \|\vu_{k+1}-\vu_k\|_2\le\sqrt{2e_k}.
\]
The upper bounds $\sqrt{2e_k}$ are eventually bounded by a
geometric sequence with ratio $\sqrt{1-1/(2C)}<1$. The sum of
the step lengths is finite. Thus the orbit is Cauchy in the closed
square, and
continuity makes its limit a fixed point.
\end{proof}

The constant $C$ can be chosen using all cells of the instance.
The iteration at which the geometric bound starts may depend on the
orbit. No uniform polynomial convergence time follows.

\subsection{The same KKT test with and without the objective}\label{sec:models}

For the comparison in Table~\ref{tab:distinction} we keep the input
model and accuracy criterion of \citet[Definition~6]{fghs}. Besides
linear gates, their circuits allow comparisons $\mathbf{1}[a>b]$
and products. A circuit of size $s$ is \emph{well-behaved} if on each
path to an output at most $\log_2 s$ products have neither input a
rational constant gate. Both problems take positive rationals $L,\eps$
in binary. Here $L$ bounds the Euclidean Lipschitz constants of the
objective and gradient, and $\eps$ is the tolerance.

\begin{theorembox}
\begin{corollary}\label{cor:standard}
Given a well-behaved circuit for $\vG$ on $[0,1]^2$, promised to be the
gradient of a $C^1$ function with the stated bounds, finding a point $\vu$
with
\[
             \dist_2(\vzero,\vG(\vu)+N_{[0,1]^2}(\vu))\le\eps
\]
is $\PPAD$-complete. With a well-behaved circuit also supplied for the
objective, the corresponding promised problem is $\CLS$-complete.
\end{corollary}
\end{theorembox}

\begin{proof}
On the square the normal cone is the nonnegative span of the
outward normals of the active faces. Its coefficients are exactly
the KKT multipliers, with zero multipliers on all inactive faces.
Thus the second assertion is the KKT result of
\citet[Theorem~4.1 and Section~5]{fghs}. For the first, hardness follows
from Theorem~\ref{thm:main} at $\eps=1/64$ and the projection inequality in
Section~\ref{sec:membership}. Indeed, given a sup-norm Lipschitz bound
$L_G\ge1$ computed from our gradient circuit, we can supply $L=2L_G$.
The gradient in our reduction vanishes somewhere. Since the square
has sup-norm diameter one, $\|\vG(\vu)\|_2\le\sqrt{2}L_G$ everywhere.
Integrating along line segments gives $\Lip_2(f)\le\sqrt{2}L_G$,
and norm equivalence gives $\Lip_2(\vG)\le\sqrt{2}L_G$.

For membership, apply the linear approximation theorem of
\citet[Theorem~E.1]{fghs} to $\vG$ with sup-norm Lipschitz bound $2L$
and error $\eps/2$. This gives a linear circuit $\widetilde{\vG}$ with
$\norm{\vG(\vu)-\widetilde{\vG}(\vu)}\le\eps/2$ everywhere, since the promised
bound rules out a Lipschitz violation. Find an exact fixed point $\vu$
of $\vx\mapsto\Pi(\vx-\widetilde{\vG}(\vx))$ in $\PPAD$. Then
$-\widetilde{\vG}(\vu)\in N_{[0,1]^2}(\vu)$, so the distance in the statement
is at most $\|\vG(\vu)-\widetilde{\vG}(\vu)\|_2\le\eps/\sqrt2$.
Only the auxiliary circuit $\widetilde{\vG}$ in this membership proof
may fail to be conservative.
\end{proof}

\subsection{One minimizing and one maximizing variable}

\begin{theorembox}
\begin{corollary}\label{cor:mm}
Let $\vG=(f_x,f_y)$ be given by a linear arithmetic circuit on $[0,1]^2$,
with the promise that both outputs are the partial derivatives of a
common $C^1$ function. Finding a first-order stationary point of
$\min_x\max_y f(x,y)$ is $\PPAD$-complete, both exactly and for the test
\[
 \max\big\{|x-\clip(x-f_x(x,y))|,\ |y-\clip(y+f_y(x,y))|\big\}
       \le1/64 .
\]
Hardness holds for piecewise quadratic $f$. If the tolerance
$1/64$ is replaced by $2^{-b}$ given in binary, the problem remains
$\PPAD$-complete even when $\Lip_2(\grad f)\le1$.
\end{corollary}
\end{theorembox}

\begin{proof}
The corollary follows from the construction in Section~\ref{sec:main}.
We change the target field before constructing the objective.
For example, the gradient of $f(x,y)=xy$ is $(y,x)$. Negating
the second component gives $(y,-x)$, whose Jacobian has off-diagonal
entries $1$ and $-1$. By equality of mixed partials this new field
cannot itself be the gradient of a scalar function.

Take $\mat{J}=\diag(1,-1)$ and $\eps=1/64$ in Section~\ref{sec:target}.
With $\vDelta(\vu)=4(W(\Pi\vz)+\vz-\Pi\vz)$ the target is
\[
        \vV(\vu)=\mat J\vDelta(\vu)
        =(\Delta_1(\vu),-\Delta_2(\vu)).
\]
Its components determine the four coefficients in~\eqref{eq:heights}.
We interpolate these scalar heights and average by~\eqref{eq:average}.
By Lemmas~\ref{lem:average} and~\ref{lem:circuit} the two circuit
outputs are the partial derivatives of the same piecewise quadratic
payoff $f_{\mat J}$. The descent--ascent update subtracts
\[
   \mat J\vG_{\mat J}=(\partial_x f_{\mat J},-\partial_y f_{\mat J}).
\]
Since $\mat J^2=\mat{Id}_2$, the estimate in the proof of
Lemma~\ref{lem:decode} gives
$\norm{\mat J\vG_{\mat J}(\vu)-\vDelta(\vu)}
 =\norm{\vG_{\mat J}(\vu)-\vV(\vu)}\le 1/16$
whenever the label tests fail to find an answer. The stationarity
test in the statement is exactly $\gap_{\mat J\vG_{\mat J}}(\vu)\le1/64$,
so the lemma proves hardness.

For membership, given any input $\vG$, the map $\vu\mapsto\Pi(\vu-\mat{J}\vG(\vu))$
is a linear arithmetic circuit. An exact fixed point satisfies both
first-order conditions. For the normalized hardness result, scale
$\vG_{\mat{J}}$ by $\alpha$ as in Theorem~\ref{thm:pure}. Here $L_G$ is computed from the circuit for
$\vG_{\mat J}$. Since $\mat{J}$ preserves both norms, the same
Lipschitz bounds hold for $\alpha\mat J\vG_{\mat J}$. Equation~\eqref{eq:inside}
applied to $\alpha \mat{J}\vG_{\mat{J}}$ makes projection unnecessary, so a displacement
at most $\alpha/64$ implies $\norm{\mat{J}\vG_{\mat{J}}(\vu)}\le1/64$. This implies the required gap bound by
Section~\ref{sec:membership}. We make no convergence claim for
descent--ascent.
\end{proof}

\Needspace{14\baselineskip}
\section{Computing the potential and recognizing gradients}\label{sec:values}

We return to linear arithmetic circuits. Given $\vG=\grad p$, one can
recover the objective up to an additive constant by integration,
\[
                 p(\vu)-p(\vzero)=\int_0^1 \vG(t\vu)^\top \vu\,dt .
\]
The integrand is piecewise affine, but a segment can meet
exponentially many regions. We first show what efficient access to the
integral would imply for the search problem. We then show how a single difference of
values on the same family of circuits can encode a counting problem.
In this section we take $\eps=1/64$ in~\eqref{eq:goal} and use the
minimization construction with $D=2$.

\subsection{How much accuracy suffices for local search?}

\begin{proposition}\label{cor:values}
Suppose that, for the circuits $\vG$ produced in Theorem~\ref{thm:main},
one can approximate $p(\vu)-p(\vzero)$ at rational inputs within $2^{-m}$ in
time polynomial in the circuit size, the bit length of $\vu$ and $m$.
Then $\PPAD=\CLS$.
\end{proposition}
\begin{proof}
Set $\eta=1/64$. Compute a power-of-two sup-norm Lipschitz bound $L_G\ge1$ for $\vG$
as in Section~\ref{sec:smooth}. Choose the largest spacing of the form
$\Delta=2^{-d}\le\eta/L_G$. If a grid point $\vu$ fails~\eqref{eq:goal},
some coordinate of $\vu-\Pi(\vu-\vG(\vu))$ has magnitude greater
than $\eta$. In that coordinate $|G_i(\vu)|>\eta$ and the distance
to the boundary in the downhill direction exceeds $\eta$ as well.
Hence $\vd=-\sign(G_i(\vu))\ve_i$ gives a feasible grid neighbor
$\vu'=\vu+\Delta\vd$. Along this segment
$\vG(\vu+t\vd)^\top\vd\le-|G_i(\vu)|+L_G t$, so
\[
           p(\vu')-p(\vu)\le\int_0^\Delta(-\eta+L_G t)\,dt
           =-\eta\Delta+L_G\Delta^2/2\le-\eta\Delta/2.
\]
Choose the least $m$ with $2^{-m}\le\eta\Delta/16$. At each grid point
use the assumed deterministic algorithm and round its output down to a
multiple of $2^{-m}$. The error in a comparison is at most
$2\cdot 2^{1-m}\le\eta\Delta/4$, so the strict improvement survives. Since $\vG$ has a zero, $|p(\vu)-p(\vzero)|\le2L_G$.
Adding $2L_G+1$ and multiplying by $2^m$ gives a nonnegative integer
objective of polynomial bit length.

The grid points have polynomial-size addresses. Start at the origin
and test the at most four neighbors for improvement. This is a $\PLS$
formulation in which every local optimum passes~\eqref{eq:goal}.
Composing with the decoder places \EOL{} in $\PLS$, so
$\PPAD=\PPAD\cap\PLS=\CLS$ \citep{fghs}.
\end{proof}

The proof uses the values only to order neighboring points. More
generally, any polynomial-time computable polynomial-bit ranking that
strictly decreases on the indicated improving moves would suffice.

\Needspace{9\baselineskip}
\paragraph{A fixed accuracy for function values.}
What if we supply a value circuit with a very small additive error
fixed in advance? Even the zero circuit can meet this requirement on
hard instances.

\begin{proposition}\label{prop:small}
Given an \EOL{} instance and a nonnegative integer $b$ in unary,
a variant of the reduction in Theorem~\ref{thm:main} produces an
instance with $|p(\vu)|\le2^{-b}$ everywhere in time polynomial in the
joint input length. The tolerance in~\eqref{eq:goal} remains $1/64$.
In particular, supplying the zero circuit as a uniform
$2^{-b}$ approximation to $p$ preserves hardness.
\end{proposition}
\begin{proof}
By~\eqref{eq:table} each $K(i,j)$ is the sum of at most $N$
terms of magnitude at most one. Thus $|K(i,j)|\le N$ and
$|H(i)|=|K(i,N)|\le N$. Put $U=4(1+2D)$ as in the proof of
Lemma~\ref{lem:direction}. Choose the least integer $k$ for which
\[
          h=2^{-k}\le\min\left\{\frac1{64NL},
                                    \frac{2^{-b}}{4UN}\right\},
          \qquad s=h/N .
\]
The two edge coefficients $A,B$ have magnitude at most $U$,
and $|A'-A|,|B'-B|\le Lh\le 1/(64N)\le U$. Therefore
\[
   |P_{ij}|\le hN\bigl(|A|+|B|+|A'-A|+|B'-B|\bigr)
             \le4hNU\le 2^{-b}.
\]
Affine interpolation in a triangle takes convex combinations of
its vertex heights. Averaging in~\eqref{eq:average} preserves the
same bound, so $|p|\le2^{-b}$. The proofs of
Lemmas~\ref{lem:direction}--\ref{lem:decode} only require
$Lh\le1/(64N)$ and the specified relation between $s$ and $h$.
The new $k$ grows by at most $O(b+n+\log U)$, so all addresses and
circuit constants retain polynomial bit length.
\end{proof}

Using $b+1$ in the construction makes zero a valid $2^{-b}$ approximation
to every difference $p(\vu)-p(\vv)$ as well. Here $b$ is chosen before
constructing the instance. The Lipschitz bound can grow with $b$. Proposition~\ref{cor:values} uses precision
chosen \emph{after} the instance and its Lipschitz bound are known.

\subsection{A counting problem on a single edge}

The sum defining $H$ can encode the number of satisfying inputs of
a Boolean circuit. We read that sum on one edge and compute the
effect of averaging exactly. We write $\sharpP$ for
the class of functions counting polynomially verifiable witnesses of a
specified polynomial length \citep{valiant}. Given a Boolean circuit, our
reductions construct a gradient circuit, two points and a tolerance in
polynomial time. From any rational estimate of polynomial bit length
within this tolerance, we recover the number of satisfying inputs in
polynomial time.

\Needspace{11\baselineskip}
\begin{theorembox}
\begin{theorem}\label{thm:hardvalues}
Given a circuit for $\vG=\grad f$ produced by the reduction in
Theorem~\ref{thm:main}, two points $\vu,\vv\in[0,1]^2$ with rational
coordinates whose denominators are powers of two, and a positive
rational tolerance $\eta$ in binary, computing a rational number
$r$ of polynomial encoding length satisfying
\[
    \bigl|r-(f(\vu)-f(\vv))\bigr|\leq\eta
\]
is $\sharpP$-hard. This holds even when $\eta=h/1024$, where
$h=2^{-k}$ is the side length of the coarse squares in~\eqref{eq:grids}.
\end{theorem}
\end{theorembox}

\begin{proof}
Let $\varphi$ be a Boolean circuit on $m$ input bits and let
$C_\varphi$ count its satisfying inputs. Put $B=2^m$ and $N=16B$.
On labels $0,\ldots,N-1$ include the edge $0\to1$ and, for
$0\le i<B$, include
\[
                 2+i\ \longrightarrow\ N/2+i
          \quad\text{if and only if }\varphi(i)=1.
\]
There are no other edges. These source and sink ranges are
disjoint, so the two neighbor circuits need only check the ranges
and evaluate $\varphi$ at most once. This is a valid \EOL{} instance
even though one answer, vertex $1$, is known.

Let $i_*=3N/8=6B$. All additional sources are below $i_*$, since
$B+1<6B$, and all their sinks are above $i_*$, since $N/2=8B$.
The only sink below $i_*$ is vertex $1$. Thus
\begin{equation}\label{eq:count-height}
    \sum_{1\le v<i_*}a_v=1-C_\varphi,\qquad
    H(i_*)=\frac38-(1-C_\varphi)=C_\varphi-\frac58 .
\end{equation}
Consider the horizontal coarse edge with left endpoint
$\vu_0=(0,1/2)$ and let $\vu_1=\vu_0+(3h/8,0)$. Both points are
fine vertices since $3h/8=i_*s$. The coefficient of this edge is
$A=V_1(\vu_0)$, computable exactly from the coloring circuit.
Lemma~\ref{lem:target} gives $A\le-4Da=-2$ because $D=2$.
Equations~\eqref{eq:traces} and~\eqref{eq:count-height} imply
\[
   P(\vu_1)-P(\vu_0)=hA\bigl(H(i_*)-H(0)\bigr)
                    =hA(C_\varphi-5/8).
\]

For $j=0,1$ let $\vb^-_j$ be the lower triangle slope of the
fine square with lower left vertex $\vu_j$. In that square the
segment $\vu_j+\theta\vw$ has local coordinates
$(\theta/2,\theta/2)$ in units of $s$. Their sum is at most one,
so the entire segment lies in the closed lower triangle. Hence
\[
 f(\vu_j)-P(\vu_j)
     =\int_0^1 \theta(\vb^-_j)^\top\vw\,d\theta
     =\tfrac12(\vb^-_j)^\top\vw .
\]
Both slopes are computable in polynomial time by
Lemma~\ref{lem:direction}. From an estimate $r$ of
$f(\vu_1)-f(\vu_0)$ form
\[
    \widehat C=\frac{r-\tfrac12(\vb^-_1-\vb^-_0)^\top\vw}{hA}
                         +\frac58 .
\]
Then $|\widehat C-C_\varphi|\le(h/1024)/(h|A|)\le1/2048$.
Rounding to the nearest integer recovers $C_\varphi$. All numbers
used in this computation have polynomial bit length.
\end{proof}

The same reduction applies to the normalized potential $\widehat f$
of Theorem~\ref{thm:pure} at accuracy $\alpha h/1024$. Divide the reported
difference by the known $\alpha$ before decoding. The additive
normalization cancels.

\subsection{Removing the promise}\label{sec:promise}

The preceding reductions use circuits known to be gradients. We now
ask how to check this assumption. The next two results use the same
univariate circuit in different
coordinates of a planar field. In the first placement a satisfying
assignment obstructs conservativity. In the second the field is always
conservative and its integral counts the satisfying assignments.

\begin{theorembox}
\begin{theorem}\label{thm:rec}
Given a linear arithmetic circuit $\vG\colon[0,1]^d\to\R^d$, deciding
whether $\vG$ is the gradient of a $C^1$ function is $\coNP$-complete. This holds for every fixed $d\ge2$ and for variable $d$, even
with strict outward signs on every face.
\end{theorem}
\end{theorembox}

\begin{proof}
We prove $\NP$-completeness of the complement. A witness specifies
one input at every minimum and maximum gate. These
choices make all gates affine functions of the input, say $\vG(\vx)=\mat{A}\vx+\vb$ at the output, and the
weak inequalities justifying the choices cut out a polytope in the cube. We require that the
polytope have nonempty interior and that $\mat{A}\ne \mat{A}^{\mathsf T}$.

Both tests take polynomial time. For the first, discard identically true constant inequalities,
reject false ones, and maximize a common slack in the remaining inequalities and the bounds of
the cube. Accept the first test exactly when this linear program
has a positive optimum. A point attaining positive slack has an
open ball in the polytope. Conversely, an interior point satisfies
every nonconstant inequality strictly, since equality would allow
an arbitrarily small step across its defining hyperplane. In particular a tie throughout a region causes no
trouble. The coefficients have polynomial bit length by the same denominator bound as in
Section~\ref{sec:smooth}.

To prove that these witnesses suffice, first suppose $\vG=\grad f$.
On the interior of a full-dimensional piece, $\vG$ is affine, so $f$ is
twice continuously differentiable there and $\mat{A}$ is symmetric by equality
of mixed partials. Conversely, if $\mat{A}$ is symmetric on every full-dimensional piece, we have on each such
piece a potential
\[
                      \tfrac12\vx^{\mathsf T}\mat{A}\vx+\vb^{\mathsf T}\vx .
\]
The full-dimensional pieces cover the cube,
since their union is closed and the remaining finitely many pieces have empty interior. Cut any
triangle by their facet hyperplanes, ignoring those that contain the whole triangle. Each
resulting polygon lies in a single closed piece. Indeed, the signs of
all facet tests are fixed on its relative interior, including the tests
that vanish identically on the triangle. Thus the local quadratic
gives zero circulation around the polygon. Internal edges cancel by
continuity of $\vG$, even along faces shared by several pieces. Thus the circulation around every triangle is zero. Integrating
from the origin to $\vx$ along a straight line now defines a function $f$ with
\[
 f(\vx+\vv)-f(\vx)=\int_0^1\vG(\vx+t\vv)\cdot \vv\,dt
            =\vG(\vx)\cdot \vv+o(\|\vv\|_2),
\]
by considering the triangle with vertices $\vzero,\vx,\vx+\vv$.

For hardness we shall fit all truth assignments of a 3-CNF formula $\phi$ on $n\ge1$ variables
into the unit interval. Put
\[
             T(t)=\min\{2t,2-2t\},\qquad z_i=T^{i-1}(t).
\]
Here powers denote iteration. Variable $i$ is true if $z_i>1/2$. Each assignment occupies the
interior of one interval $[j2^{-n},(j+1)2^{-n}]$. Indeed, on each
half of $[0,1]$ the map $T$ is an affine bijection onto $[0,1]$.
Inductively $T^i$ maps each interval for the first $i$ truth values
affinely onto $[0,1]$. The next choice halves that interval, giving
both extensions and no repetitions.

Represent a variable $i$ and its negation, respectively, by
\[
                      (2z_i-1)_+,\qquad(1-2z_i)_+,
\]
where $u_+=\max(0,u)$. Replace OR by max and AND by min, obtaining $H_\phi$. Put
\[
                  h(t)=\min\{H_\phi(t),2^{-n}T^{n+1}(t)\}.
\]
In the interior of each interval the first expression is positive
exactly when variable $i$ is true, and the second exactly when it
is false. Thus on each open interval $H_\phi$ is positive if and only
if the corresponding assignment satisfies $\phi$. The factor
$T^{n+1}$ is positive in each such interior and vanishes at all
division points since $T^n$ maps each closed interval affinely
onto $[0,1]$. Consequently $h$ is positive
inside each satisfying interval and zero everywhere else. Its circuit
has linear size since we share the iterates.

Now take
\[
                  \vG(x,y)=(2x-1,\,2y-1+h(x)).
\]
The two off-diagonal entries of the Jacobian on each open strip of linearity are $0$ and
$h'(x)$. They agree everywhere on these strips exactly when $h$ is constant, that is,
identically zero. Hence the circuit fails to compute a gradient exactly when $\phi$ is
satisfiable. As $0\le h\le1/2$, the signs are strictly outward. For higher dimensions append
$2x_i-1$ in the remaining coordinates.
\end{proof}

\subsection{Constant-error integration in one dimension}

For a second counting result we use the circuits just constructed.
This time the accuracy is constant and the dimension can be one.

\begin{theorembox}
\begin{theorem}\label{thm:count}
Given a linear arithmetic circuit for the gradient of a $C^1$ function $f$ on the unit square,
computing $f(1,0)-f(0,0)$ to within $1/4$ is $\sharpP$-hard, even with strict outward
signs. This holds already on the unit interval for $f(1)-f(0)$.
\end{theorem}
\end{theorembox}

\begin{proof}
Move the very same $h$ to the \emph{first} coordinate and take
\[
          \vG(x,y)=\big(2x-1+2^{2n+1}h(x),\,2y-1\big).
\]
This field is a gradient with strict outward signs. For \emph{any} potential $f$
of this field,
\[
                 f(1,0)-f(0,0)=\#\{\text{satisfying assignments of }\phi\}.
\]
To see this, let $d$ be the distance to the nearer endpoint of a
satisfying interval. In each clause some variable or negation is
true on the interior. Its corresponding affine function has slope
of magnitude $2^i\ge2$ and nonnegative endpoint values, so its value
is at least $2d$. Taking the maximum in each clause and then the
minimum over clauses gives $H_\phi\ge2d$. Since $T^n$ maps this
interval affinely onto $[0,1]$, we have $2^{-n}T^{n+1}=2d$.
Thus $h$ equals $2d$ there. Its graph on this interval forms a
triangle of base and height $2^{-n}$ and area $2^{-2n-1}$.
Multiplying by $2^{2n+1}$ makes the integral one per satisfying
interval, and the integral of $2x-1$ on $[0,1]$ is zero. Even computing one potential
difference to within $1/4$ is therefore $\sharpP$-hard. The usual conversion of a circuit
to 3-CNF gives each satisfying input a unique extension to the gate variables. The first
coordinate alone proves the same hardness in one dimension, where finding a zero is easy.
\end{proof}

\subsection{A total search problem}

The certificate in Theorem~\ref{thm:rec} allows us to remove the gradient
promise without asking the algorithm to decide whether it holds.

\begin{theorembox}
\begin{corollary}\label{cor:total}
Given \emph{any} linear arithmetic circuit $\vG\colon[0,1]^2\to\R^2$, find either a solution of~\eqref{eq:goal} or a
witness as in Theorem~\ref{thm:rec} that $\vG$ is not a gradient. This total problem is
$\PPAD$-complete. If we also allow a point on a face witnessing failure of the strict outward
sign, we may replace~\eqref{eq:goal} by $\norm{\vG(\vu)}\le1/64$ or even by $\vG(\vu)=\vzero$.
\end{corollary}
\end{theorembox}

\begin{proof}
We require rational output points of polynomial encoding length.
Section~\ref{sec:membership} shows that such a fixed point always exists.
For membership, find an exact fixed point of $\vu\mapsto\Pi(\vu-\vG(\vu))$. This
solves~\eqref{eq:goal}. An interior fixed point is a zero, and at a boundary fixed point
$u_i=0$ implies $G_i(\vu)\ge0$, while $u_i=1$ implies $G_i(\vu)\le0$. For hardness, the instances of Theorem~\ref{thm:main} keep both promises.
\end{proof}

\paragraph{Why integration and stationarity differ on the line.}
A univariate linear circuit $g$ always has an antiderivative.
If $g(0)\ge0$ or $g(1)\le0$, the corresponding endpoint is a KKT point.
Otherwise bisection maintains an interval with opposite signs. This even
gives an exact polynomial-time algorithm. The endpoints of all components
of the zero set are rational with denominators at most $2^b$ for a
computable polynomial $b$ in the input length, by the affine branch
bounds of Section~\ref{sec:smooth}. Unless an exact zero was found earlier,
after $2b+2$ bisections the interval contains a zero-set endpoint and at
most one rational of that denominator bound. The distance from the midpoint to that endpoint is less than
$1/(2q^2)$ for its denominator $q\le2^b$. Hence it occurs among the
continued fraction convergents of the midpoint. Test these convergents
until a zero is found. This explains why Theorem~\ref{thm:count}
alone would give no hardness result for stationarity.

\Needspace{12\baselineskip}

\section{End-of-Line without cycles}\label{sec:acyclic}

Our results thus far highlight the computational distinction between the mere existence of a potential and efficient access to its values. In this section, we explore the same
distinction in the discrete setting of \EOL{}.

Recall that a finite directed graph is acyclic if and only if
it admits a potential function that strictly increases along
every directed edge. In fact, such a potential rules out directed
cycles, and conversely, the position of each vertex in a
topological ordering defines a valid potential. However, when the graph is succinctly represented by Boolean
circuits, a topological ordering may have exponential length,
and the existence of a potential alone does not guarantee that
it can be evaluated efficiently.

We show that \EOL{} remains $\PPAD$-complete when the
underlying graph is promised to be acyclic. In fact, the \PPAD-hardness persists even under the stronger promise
that there exists a polynomial-size circuit computing a
strictly increasing potential, although the circuit itself
is not given as part of the input.

\subsection{Eliminating cycles}

In \EOL{} we identify the $n$-bit strings with $\{0,\ldots,N-1\}$, where
$N=2^n$ and $n\ge1$. Following the standard convention in \citet{pap}, we use two Boolean circuits $\mathsf{Succ}$ and $\mathsf{Pred}$
to describe the graph. Retain the edge $u\to v$ if and only if $u\ne v$,
$\mathsf{Succ}(u)=v$ and $\mathsf{Pred}(v)=u$. We take
$\mathsf{Pred}(0)=0$, $\mathsf{Succ}(0)\ne0$ and
$\mathsf{Pred}(\mathsf{Succ}(0))=0$. A \emph{source} has indegree zero and
outdegree one, and a \emph{sink} has indegree one and
outdegree zero. We call either an
\emph{endpoint}. Given the source $0$, the task is to find another
endpoint. Isolated vertices are not accepted as answers.

Without loss of generality, we assume that both circuits return the vertex itself whenever the corresponding neighbor is missing.
Indeed, we can enforce this convention by checking whether the successor and predecessor circuits agree on each proposed edge. Under this convention, a vertex $v\neq 0$ is a solution
if and only if exactly one of the two conditions
$\mathsf{Succ}(v)=v$ and $\mathsf{Pred}(v)=v$ holds. We write \EOLNC{} for the same
problem with the promise that the graph has no cycles. We have the following theorem.



\begin{theorembox}
\begin{theorem}\label{thm:acyclic}
\EOLNC{} is $\PPAD$-complete. The hardness continues to hold even if there exists a polynomial-size
circuit that computes a strictly increasing potential.
\end{theorem}
\end{theorembox}

\begin{proof}
The membership follows by the observation that any \EOLNC{} instance is also an \EOL{} Instance. For hardness, we exploit the fact that whether a given vertex
$y$ is a solution can be determined using only a constant
number of evaluations of the predecessor and successor circuits.
This allows us to embed an exhaustive search for a solution
along every directed edge. Specifically, we replace each edge
with a path that enumerates all vertices of the original
\EOL{} instance, breaking the path whenever a valid solution
is encountered. The totality of \EOL{} ensures that no
replacement path remains intact, thereby eliminating all
directed cycles.

In more detail, for each original vertex $v$, we introduce a vertex $B(v)$. For each original edge $u\to v$
and each candidate vertex $y\in\{0,\ldots,N-1\}$, we introduce two
auxiliary vertices $A(u,y)$ and $C(u,y)$.
Replace the edge $u\to v$ by the following directed path:
\[
  B(u)\to A(u,0)\to C(u,0)\to A(u,1)\to C(u,1)\to\cdots
        \to A(u,N-1)\to C(u,N-1)\to B(v).
\]
The vertex $B(v)$ retains the degree of $v$ in the original graph, so $B(0)$ is the
distinguished source and every other endpoint $B(v)$ decodes to a solution $v$. Moreover, we delete the edge $A(u,y)\to C(u,y)$ whenever $y$ is a solution of the original \EOL{} instance.
Each edge deletion creates a sink $A(u,y)$ and a source $C(u,y)$, both
decoding to the solution $y$. Thus, every endpoint of the new graph other than $B(0)$
yields a solution to the original \EOL{} instance.

Each vertex of the constructed graph can be encoded using $2n+2$ bits. Specifically, we encode vertices $B(u)$, $A(u,y)$ and $C(u,y)$ as
$(00,u,0^n)$, $(01,u,y)$ and $(10,u,y)$, respectively. All unused encodings correspond to isolated vertices,
including $A(u,y)$ and $C(u,y)$ when $u$ has no outgoing edge.
We represent the new graph using the successor and predecessor circuits. In particular, for each original vertex $u$, we define
\[
\mathsf{Succ}'(B(u))=
\begin{cases}
    A(u,0), & \text{if } \mathsf{Succ}(u)\ne u,\\
    B(u), & \text{otherwise},
\end{cases}
\]
and
\[
\mathsf{Pred}'(B(u))=
\begin{cases}
    C(\mathsf{Pred}(u),N-1),
        & \text{if } \mathsf{Pred}(u)\ne u,\\
    B(u), & \text{otherwise}.
\end{cases}
\]
For each $u$ with $\mathsf{Succ}(u)\ne u$ and each
$y\in\{0,\ldots,N-1\}$, define
\[
\mathsf{Succ}'(A(u,y))=
\begin{cases}
    A(u,y), & \text{if $y$ is a solution},\\
    C(u,y), & \text{otherwise},
\end{cases}
\]
\[
\mathsf{Pred}'(A(u,y))=
\begin{cases}
    B(u), & \text{if } y=0,\\
    C(u,y-1), & \text{otherwise},
\end{cases}
\]
and
\[
\mathsf{Succ}'(C(u,y))=
\begin{cases}
    B(\mathsf{Succ}(u)), & \text{if } y=N-1,\\
    A(u,y+1), & \text{otherwise},
\end{cases}
\]
\[
\mathsf{Pred}'(C(u,y))=
\begin{cases}
    C(u,y), & \text{if $y$ is a solution},\\
    A(u,y), & \text{otherwise}.
\end{cases}
\]
Observe that all new Boolean circuits can be computed
using local information and a constant number of evaluations of the original circuits.

What remains is to show that the constructed graph does not contain any cycles. Partition the vertices into $2N+1$ levels according to their
type and candidate index $y$. Namely, let
\[
    \mathcal B=\{B(u):0\le u<N\},\quad
    \mathcal A_y=\{A(u,y):0\le u<N\},\quad
    \mathcal C_y=\{C(u,y):0\le u<N\}.
\]
Before the edge deletion, each directed path $B(u) \to B(v)$ traverses the levels in the following cyclic order
\[
\mathcal B,\mathcal A_0,\mathcal C_0,\mathcal A_1,\mathcal C_1,
\ldots,\mathcal A_{N-1},\mathcal C_{N-1}, \mathcal B.
\]
Since every edge advances exactly one level in this cyclic
order, any directed cycle must traverse every level at least
once. In particular, for every $y\in\{0,\ldots,N-1\}$, such
a cycle must contain an edge from $\mathcal A_y$ to
$\mathcal C_y$.

From totality, we can fix a solution $y^*$ of the original \EOL{} instance. By construction, all edges from
$\mathcal A_{y^*}$ to $\mathcal C_{y^*}$ are deleted.
As the result, there is no directed cycle in the constructed graph. Moreover, cutting the cyclic order immediately before
$\mathcal C_{y^*}$ yields an ordering with
$\mathcal C_{y^*}$ first and $\mathcal A_{y^*}$ last.
Every remaining edge advances exactly one level in this ordering, which yields a strictly
increasing potential.

To represent the potential by a succinct circuit, write
\[
    \ell(B(u))=0,\quad
    \ell(A(u,y))=2y+1,\quad
    \ell(C(u,y))=2y+2.
\]
Fix a solution $y^*$, we define the potential
\[
    \Phi(w)=\big(\ell(w)-(2y^*+2)\big)\bmod(2N+1).
\]
Notice that before the edge deletion, for every edge $w\to w'$, we have
$\Phi(w')\equiv\Phi(w)+1 \mod ({2N+1})$.
The only edges along which the potential wraps around from
$2N$ to $0$ are those of the form
$\mathcal{A}(u,y^*)\to \mathcal{C}(u,y^*)$, all of which have been deleted.
Thus, every remaining edge increases $\Phi$ by
exactly one.

For any fixed solution $y^*$, the potential $\Phi$ admits
a Boolean circuit of size $O(n)$. We emphasize that the
reduction itself neither requires knowledge of $y^*$ nor
outputs the potential circuit. In fact, if such a potential
circuit could be constructed in polynomial time, we would
obtain a polynomial-time reduction from \EOL{} to
\EOPL{}~\citep{goos}, implying $\PPAD=\CLS$.
\end{proof}

\begin{remark}
\cite{wang} recently introduced a related cycle-elimination procedure in the context of globally convergent Nash dynamics. We obtained our result on \EOLNC{} independently in the summer of 2026, while investigating the computational complexity of two-dimensional min–max optimization. Our construction differs in that each candidate vertex is tested at the same level across all replacement paths, simplifying the construction of a succinct potential circuit. The same potential argument can also be adapted to Wang’s construction by hardwiring a fixed solution and computing the position at which each scan encounters it.
\end{remark}

\subsection{Preserving the endpoints}

The previous reduction may introduce exponentially many
solutions corresponding to a single solution of the original \EOL{}
instance. Indeed, each original solution creates two additional
endpoints for every edge of the original graph.
We present an alternative reduction that preserves each
endpoint exactly once. This stronger guarantee may be of
independent interest.

\begin{theorembox}
\begin{theorem}\label{thm:acyclic-bijection}
There is a polynomial-time reduction from \EOL{} to \EOLNC{} with a
bijection between the endpoints of the two graphs. The bijection preserves
sources and sinks and maps the distinguished source to the
distinguished source.
\end{theorem}
\end{theorembox}

\begin{proof}
Take a square array of $2N$ rows and $2N$ columns. Number the rows from
bottom to top and the columns from \emph{right to left}, starting at zero.
Let $I_i$ be the input on the left of row $i$ and $O_j$ the output at the
top of column $j$. For each original vertex $v$ we introduce a \emph{return edge}
$$O_{N+v}\to I_v.$$ Moreover, we introduce \emph{matching edges} as follows.
\[
\begin{array}{ll}
  I_u\to O_{N+v} & \text{for each edge }u\to v,\\
  I_v\to O_{N+v} & \text{for each isolated vertex }v,\\
  I_{N+v}\to O_{N+v} & \text{for each source }v,\\
  I_v\to O_v & \text{for each sink }v .
\end{array}
\]
We call an input or an output \emph{active} if it is incident to at least
one edge. By construction, every active input is matched to exactly
one active output, and vice versa. For instance, $O_{N+v}$
is matched depending on whether $v$ has a predecessor, is isolated, or
is a source. Let $\pi$ denote the partial permutation defined by
$\pi(i)=j$ whenever $I_i$ is matched to $O_j$.
Both $\pi$ and $\pi^{-1}$ can be evaluated using a constant
number of queries to the original successor and predecessor
circuits and $O(n)$ additional Boolean evaluations.
Explicitly, for \(0\le v<N\), write
\[
\pi(v)=
\begin{cases}
N+\mathsf{Succ}(v),&\text{if }v\text{ has a successor},\\
N+v,&\text{if }v\text{ is isolated},\\
v,&\text{if }v\text{ is a sink},
\end{cases}
\]
and
\[
\pi^{-1}(N+v)=
\begin{cases}
\mathsf{Pred}(v),&\text{if }v\text{ has a predecessor},\\
v,&\text{if }v\text{ is isolated},\\
N+v,&\text{if }v\text{ is a source}.
\end{cases}
\]
By construction, the only endpoints of the new graph are
the inputs $I_{N+v}$ for each source $v$ and the outputs
$O_u$ for each sink $u$ of the original graph. The
distinguished source $0$ corresponds to $I_N$, and every
other endpoint yields a solution to the
original \EOL{} instance. 

Following a matched pair and then a return edge takes $I_u \to O_{N+v} \to I_v$
whenever $u\to v$ is an original edge. This would recreate every cycle in the original graph.
Our goal is therefore to modify the routing so that the resulting graph
is acyclic while preserving the matched inputs and
outputs, thereby preserving all original endpoints. This establishes a bijection between
the endpoints of the original \EOL{} instance and the transformed graph that
preserves sources and sinks.

\paragraph{Why the graph is acyclic.}
We first route each matched pair to go east along its row, then north up its column.
Any midpoint of each cell side serves as a vertex in the new graph, and adjacent cells share a midpoint. Inside a cell we connect entering to leaving midpoints
by straight segments. When two routes cross, join west to north and
south to east instead, as in the two-dimensional fixed point routing
of \citet{cd}.  Figure~\ref{fig:acyclic}
shows the effect of applying this rule at every crossing.

\begin{figure}[htbp]
\centering
\begin{tikzpicture}[x=.65cm,y=.49cm,font=\small,>=stealth,
  route/.style={line width=1.15pt,->,line join=round},
  first/.style={pathblue},second/.style={pathred}]
\foreach \offset in {0,10.3}{
 \begin{scope}[shift={(\offset,0)}]
  \draw[step=1,black!22,thin] (0,0) grid (8,8);
  \filldraw[fill=yellow!30,draw=black!60,thin] (2,1) rectangle (3,2);
  \foreach \i in {0,1,2,3,4}
    \node[anchor=east] at (0,\i+.5) {$I_{\i}$};
  \foreach \j in {1,4,5,6,7}
    \node[anchor=south] at (7.5-\j,8) {$O_{\j}$};
 \end{scope}
}
\draw[route,first] (0,.5)--(2,.5)--(2.5,1)--(2.5,8);
\draw[route] (0,1.5)--(6,1.5)--(6.5,2)--(6.5,8);
\draw[route] (0,2.5)--(.5,3)--(.5,8);
\draw[route] (0,3.5)--(1,3.5)--(1.5,4)--(1.5,8);
\draw[route,second] (0,4.5)--(3,4.5)--(3.5,5)--(3.5,8);
\node at (4,-.78) {Initial matching};
\begin{scope}[shift={(10.3,0)}]
\draw[route,first] (0,.5)--(2,.5)--(3,1.5)--(6,1.5)--(6.5,2)--(6.5,8);
\draw[route] (0,1.5)--(2,1.5)--(2.5,2)--(2.5,4)--(3.5,5)--(3.5,8);
\draw[route] (0,2.5)--(2.5,5)--(2.5,8);
\draw[route] (0,3.5)--(1.5,5)--(1.5,8);
\draw[route,second] (0,4.5)--(.5,5)--(.5,8);
\node at (4,-.78) {After removing all crossings};
\end{scope}
\end{tikzpicture}
\[ \text{After rerouting: }
 I_4\leadsto O_7\to I_3\leadsto O_6\to I_2\leadsto O_5\to I_1
     \leadsto O_4\to I_0\leadsto O_1 .
\]
\caption{An illustration of the crossing removal procedure
for $N=4$ with $0\to1$ and $2\leftrightarrow3$.
The blue and red paths originate at $I_0$ and $I_4$,
respectively. For clarity, the return edges are omitted. In the shaded cell, the crossing is replaced
by two turns, connecting west to north and south to east.
Crucially, removing all crossings yields an
order-preserving matching: the output indices
corresponding to $I_0,\ldots,I_4$ change from
$(5,1,7,6,4)$ to $(1,4,5,6,7)$, while the sets of active
inputs and outputs remain unchanged. Together with the
return edges, the resulting matching induces a single
directed path from the extra input $I_4$ (which corresponds to the source $0$) to the extra
output $O_1$ (which corresponds to the sink $1$). Here, $\leadsto$ denotes a matching path
in the right panel and $\to$ denotes a return edge.}
\label{fig:acyclic}
\end{figure}

The rerouting procedure preserves the indegree and outdegree of each vertex, thus every active interior vertex has
exactly one incoming and one outgoing edge. Since every matching edge moves eastward and northward, $x+y$ is strictly increasing along every matching edge.
Thus, the matching edges alone cannot form a directed cycle.

It remains to show that even adding the return edges does not
introduce any directed cycles. Let $\pi'$ denote the partial permutation induced by the rerouting,
we claim that $\pi'$ is order-preserving, that is,
\[
    i<j \implies \pi'(i)<\pi'(j)
\]
for every pair of matched inputs $I_i$ and $I_j$.
Indeed, suppose there exist indices $i$ and $j$ such that $i < j$ and $\pi'(i) > \pi'(j).$ Since the rows are numbered from
bottom to top and the columns from right to left, the two directed paths $I_i \to O_{\pi'(i)}$ and $I_j \to O_{\pi'(j)}$
must intersect, contradicting the construction.

Let $d\ge 1$ denote the number
of sinks in the original graph, then among the $2N$
inputs and $2N$ outputs, exactly $N+d$ inputs and $N+d$
outputs are active. Crucially, the $d$ extra inputs
appear after all ordinary inputs, whereas the $d$
extra outputs appear before all ordinary outputs.

Recall that the return edge takes the form $O_{N+v}\to I_v$. Consider any ordinary input $I_i$ with $i<N$. If its matching
path terminates at an output $O_j$ with $j < N$, then no return edge is
available. Otherwise, suppose that it terminates at $O_{N+j}$.
Since the matching is order-preserving, the number of active
inputs before $I_i$ must equal the number of active outputs
before $O_{N+j}$. The former is exactly $i$, whereas the
latter is $d+j$, accounting for the $d$ active extra outputs
and the $j$ ordinary outputs. Therefore, it holds that $i=d+j$ and thus $j=i-d<i$.

On the other hand, following the corresponding return edge yields
\[
    I_i \to O_{N+j}\to I_j.
\]
Suppose, for contradiction, that the resulting graph contains
a directed cycle with return edges. Let $I_{i_1},\ldots,I_{i_k}$ denote the inputs reached
immediately after traversing the return edges along the cycle. From the preceding argument, we have
\[
    i_1>i_2>\cdots>i_k>i_1,
\]
a contradiction. Hence, the resulting graph is acyclic even with return edges.

\paragraph{Computing the neighbors.}
It remains to show that the successor and predecessor circuits
of the transformed graph can be constructed in polynomial time.
Crucially, removing a crossing within a cell changes only the
pairing between its entering and leaving midpoints. Thus, the rerouting can be made using only local information and
the original ordering $\pi$.

Specifically, consider the cell in row $i$ and column $j$. Prior to rerouting,
a path traverses the cell horizontally if $\pi(i)<j$, vertically
if $\pi^{-1}(j)<i$, and turns from west to north if $\pi(i)=j$.
Whenever both a horizontal and a vertical path traverse the cell,
we replace the crossing by two turns, connecting west to north
and south to east. Therefore, the predecessor and successor of any given
side midpoints can be determined by inspecting at most two incident
cells and accounting for the return edges. Since both $\pi$
and $\pi^{-1}$ are locally computable, the resulting circuits
can be constructed in polynomial time.

Finally, each side midpoint can be encoded using two grid
coordinates and an orientation bit, requiring $2n+O(1)$ bits
in total. The proof is complete.
\end{proof}


\section{Conclusion}\label{sec:conclusion}

A gradient tells us which way to move. Why should we need the objective
if we are free to find a fixed point by any means? On a sufficiently
fine grid, the objective does something quite specific. It assigns a
number to each point that certifies progress along the improving moves
we can already compute. The discrete counterpart is a numbering of
the vertices that increases along every edge.

We can eliminate all cycles from \EOL{} while retaining every source
and sink. We can also make the displacement of a continuous update
conservative and guarantee convergence from every initial point.
Both searches remain $\PPAD$-complete. Thus neither acyclicity nor
convergence suffices to put these problems in $\CLS$ unless the
classes coincide.

How much information about the objective is enough? The proof of
Proposition~\ref{cor:values} only needs a polynomial-bit ranking that
orders the relevant neighbors correctly. Such a ranking could be
quite different from the objective. Indeed, on the line a single
difference of objective values can be $\sharpP$-hard to recover
even though bisection solves the search problem. On the square, the
conservative embedding shows that computing \emph{any} such ranking
efficiently on all our instances would imply $\PPAD=\CLS$.

\paragraph{Acknowledgements} 
The research of CP was supported by ERC grant 101267783 NEAGT and by the National Science Foundation of the USA. 
AK and VP acknowledge the financial support of the Archimedes Research Unit (Athena RC) during their PhD. IP and JY were supported by NSF CCF-2454115. IP would like to thank Ioannis Anagnostides for bringing \cite{wang} to his attention and fruitful discussions.

\paragraph{Disclosure of AI use.}
During the preparation of this work, the authors used ChatGPT 6.3
to explore mathematical constructions, develop and refine proof
arguments, and improve the exposition of the
manuscript. In particular, AI assistance contributed to the development
of the conservative embedding and the associated circuit construction.
The authors take full responsibility for the mathematical correctness
and content of this paper.

\bibliographystyle{abbrvnat}
\bibliography{new_version/references}
\end{document}